\documentclass[pdflatex,sn-nature]{sn-jnl}

\makeatletter
\renewcommand\normalsize{%
   \@setfontsize\normalsize{11bp}{13.2bp}%
   \abovedisplayskip 12\p@ \@plus2\p@ \@minus1\p@
   \abovedisplayshortskip \z@ \@plus3\p@%
   \belowdisplayshortskip 3\p@ \@plus3\p@ \@minus3\p@%
   \belowdisplayskip \abovedisplayskip%
   \let\@listi\@listI}%
\renewcommand\small{%
   \@setfontsize\small{10bp}{12bp}%
   \abovedisplayskip 5\p@ \@plus3\p@ \@minus4\p@
   \abovedisplayshortskip \z@ \@plus2\p@
   \belowdisplayshortskip 3\p@ \@plus2\p@ \@minus2\p@
   \def\@listi{\leftmargin\leftmargini
               \topsep 4\p@ \@plus2\p@ \@minus2\p@
               \parsep 2\p@ \@plus\p@ \@minus\p@
               \itemsep \parsep}%
   \belowdisplayskip \abovedisplayskip}%
\makeatother
\normalsize

\usepackage{graphicx}%
\usepackage{multirow}%
\usepackage{amsmath,amssymb,amsfonts}%
\usepackage{amsthm}%
\usepackage{mathrsfs}%
\usepackage[title]{appendix}%
\usepackage{xcolor}%
\usepackage{textcomp}%
\usepackage{manyfoot}%
\usepackage{booktabs}%
\usepackage{array}
\usepackage{longtable}%
\usepackage{algorithm}%
\usepackage{algorithmicx}%
\usepackage{algpseudocode}%
\usepackage{listings}%

\usepackage{graphicx}
\usepackage{caption}
\usepackage{subcaption}
\usepackage{cleveref}
\usepackage{siunitx}

\usepackage{hyperref} 

\usepackage{csquotes}

\theoremstyle{definition}

\theoremstyle{thmstyleone}%

\theoremstyle{thmstyletwo}%

\theoremstyle{thmstylethree}%

\unnumbered

\color{black}

\begin{document}

\title[A language-model route to magnetic candidates]{A generative language-model route from compositions to DFT-tested magnetic candidates in the Ce-Co-Fe-Cu system}

\author*[1]{\fnm{Yong} \sur{Wei}}\email{yong.wei@ung.edu}
\author*[2]{\fnm{Hanning} \sur{Chen}}\email{hanning.chen@austin.utexas.edu}
\author[3]{\fnm{Tej} \sur{Lamichhane}}\email{tlamichhane@uco.edu}
\author[1]{\fnm{Lai} \sur{Wei}}\email{lai.wei@ung.edu}
\author[4]{\fnm{Hongyu} \sur{Yan}}\email{hyyan060@gmail.com}
\author[1]{\fnm{Xiuping} \sur{Tao}}\email{xiuping.tao@ung.edu}

\affil[1]{\orgdiv{Department of Computer Science and Cybersecurity}, \orgname{University of North Georgia}, \orgaddress{\city{Dahlonega}, \state{GA} \postcode{30597}, \country{USA}}}

\affil[2]{\orgdiv{Texas Advanced Computing Center}, \orgname{University of Texas at Austin}, \orgaddress{\city{Austin}, \state{TX} \postcode{78758}, \country{USA}}}

\affil[3]{\orgdiv{Department of Engineering \& Physics}, \orgname{University of Central Oklahoma}, \orgaddress{\city{Edmond}, \state{OK} \postcode{73034}, \country{USA}}}

\affil[4]{\orgdiv{School of Engineering and Physical Sciences}, \orgname{Heriot-Watt University}, \orgaddress{\city{Edinburgh}, \state{Scotland} \postcode{EH14 4AS}, \country{UK}}}

\makeatletter
\renewcommand{\corrauthemail}{%
  \href{mailto:yong.wei@ung.edu}{\nolinkurl{yong.wei@ung.edu}}; %
  \href{mailto:hanning.chen@austin.utexas.edu}{\nolinkurl{hanning.chen@austin.utexas.edu}}%
}
\makeatother

\abstract{Cerium, the most abundant rare earth, is mined in surplus. We ask which compositions of cerium with cobalt, iron, and copper carry a net magnetic moment, and in which crystal structures. A generative language model proposes compositions, and CIF-LLaMA, a fine-tuned Llama 3, writes their structures from the cell composition alone. A universal potential and a magnetism screen reduce 167,823 valid structures to 371 for density functional theory (DFT). DFT reproduced the potential's energies to 0.011~eV/atom on average, and 90\% of the 371 reach the DFT moment of ferromagnetic CeFe$_2$. Thirteen compositions absent from the training corpora, which CIF-LLaMA returned consistently, lie within 0.04~eV/atom of the convex hull and reach that moment. Five lie inside a solid solution that experiment has made, so they validate both models. The other eight, with no known phase, are proposed for synthesis. The potential and the screen make large generative searches feasible.}

\keywords{generative language model, crystal structure generation, materials discovery, machine-learned interatomic potential, graph neural network, density functional theory, rare-earth permanent magnets}

\maketitle
\section{Introduction}

This work applies machine learning to the discovery of magnetic materials: two generative language models propose compositions and then crystal structures for a chosen chemistry, and three existing tools test what they propose. This route is applied here to cerium with cobalt, iron, and copper. The supply of rare earths is treated as critical for the permanent magnets of motors and generators~\cite{gutfleisch2011magnetic}. Cerium is the most abundant rare earth, and it is produced beyond its demand as a by-product of the others~\cite{binnemans2015rare}. A cerium
compound with ferromagnetic or ferrimagnetic order would draw on an
element that is already mined and in surplus.

Cobalt and iron carry most of the magnetization of rare-earth transition-metal magnets, and cerium forms compounds with
both~\cite{buschow1977intermetallic}. Copper substitutes on their sites, as it does in Sm-Co permanent magnets~\cite{duerrschnabel2017atomic}. It is added for coercivity, which it raises in CeCo$_5$ while the magnetization and the Curie temperature fall~\cite{lamichhane2019single}. Cast Co-Cu-Fe-Ce alloys were made into permanent magnets at Bell Laboratories around 1970~\cite{nesbitt1970further}, with a coercivity that comes from precipitates of rhombohedral Ce$_2$Co$_{17}$~\cite{leamy1973structure}. Ta-, Cu-, and Fe-substituted CeCo$_5$ single crystals~\cite{lamichhane2019single} and Ce(Co,Fe,Cu)$_5$ alloy libraries~\cite{meng2018rapid} have been studied since, and the Ce-Co-Fe phase equilibria are mapped at 900~$^{\circ}$C~\cite{fartushna2018phase}. The search space is therefore the binary, ternary, and
quaternary compounds of cerium with cobalt, iron, and copper.

The question put to the route is which compositions in that space carry a net magnetic moment, and in which structures. The net moment is the first property that a permanent magnet needs, and the only one this work tests.

The question is hard because a composition fixes neither a structure
nor a net moment. Ce$_2$Co$_{17}$ alone occurs in two structure types,
hexagonal Th$_2$Ni$_{17}$ and rhombohedral
Th$_2$Zn$_{17}$~\cite{buschow1977intermetallic,ke2016origin}. A
composition with no known phase can be written into cells of many
sizes, each holding a different arrangement. Whether an arrangement
can form is a question about the structure, and so is its net moment,
a signed sum over the sites. A search must therefore propose
compositions, then structures for each, and ask two questions of
every structure: may it form, and does it carry a net moment.

Existing computational routes answer parts of the question.
High-throughput density functional theory (DFT) has found candidate
magnetic compounds~\cite{sanvito2017accelerated,vishina2020high} and
assigned magnetic order to known ones~\cite{horton2019high}, but it
starts from known or enumerated structures. In the chemistry of this work, a graph-network screen with DFT has predicted five stable Ce-Co-Cu ternary compounds and two cobalt-rich phases of high magnetization~\cite{xia2025search}. Generative models supply
new structures instead. Graph networks with active learning have
proposed millions of crystals~\cite{merchant2023scaling}, and diffusion
models generate crystals conditioned on a
property~\cite{zeni2025generative}. Language models write crystal
structures as text, either trained from scratch on crystallographic information files (CIFs)~\cite{antunes2024crystal} or fine-tuned from a general-purpose model~\cite{gruver2024fine}. Some generators aim at magnetic materials~\cite{mal2024maggen,siriwardane2023generative}. A diffusion generator with a universal potential and DFT has screened more than 3,000 yttrium and samarium transition-metal compositions for magnetic candidates~\cite{tao2026high}. Other generators work at the level of compositions, steered toward a property by their training set~\cite{fu2023material}, and some of their proposals have been validated by DFT~\cite{wei2024crystal}. Learned predictors then sort what
the generators produce, for formation
energy~\cite{xie2018crystal,chen2019graph} and for the net
moment~\cite{kaba2023prediction}. What is missing is a route that does three things for one chemistry. In such a route, a language model writes the structures of each proposed composition at every cell size, a composition is read by how consistently its structures recur, and a magnetism screen is tested by DFT.

This work contributes two generative models and their application to
the question above. The first model is a composition model: a small language model, trained on compositions alone and steered toward a property only by its fine-tuning set. It proposes, on demand, compositions of a chosen chemistry that its training corpora do not hold. The second is CIF-LLaMA: a general-purpose
language model fine-tuned to write crystal structures as CIFs from a
cell composition alone, with a CIF reader and validity criteria that make its output usable. The application runs the two models on cerium with cobalt, iron, and copper, passes what they produce through existing tools, reads each composition by how consistently its relaxed structures recur, and ends in DFT-tested candidate structures.

\begin{figure}[tbp]
\centering
\includegraphics[width=\textwidth]{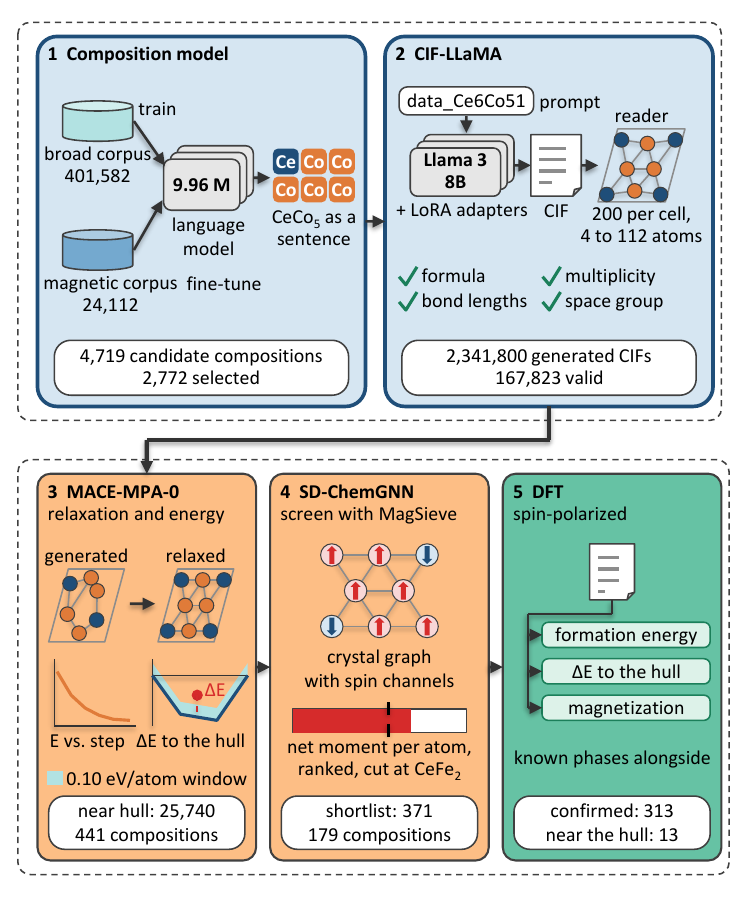}
\caption{The route of this work in five stages. The upper frame holds the two generative models of this work, the composition model (stage 1) and CIF-LLaMA (stage 2). The lower frame holds the three existing tools applied to their output, MACE-MPA-0 (stage 3), SD-ChemGNN with MagSieve (stage 4), and DFT (stage 5). Results and Methods each take the five stages in this order.}
\label{fig:pipeline}
\end{figure}

The route has five stages (Fig.~\ref{fig:pipeline}, Methods). Stages 1 and 2 are the two models. Stages 3
to 5 are existing tools: the universal interatomic potential
MACE-MPA-0, the magnetism model SD-ChemGNN and its screening
procedure MagSieve, the two from a companion
paper~\cite{wei2026sdchemgnn}, and DFT.

Stage 1, the composition model, follows Fu et
al.~\cite{fu2023material} (Methods). A
composition is written as a sentence of element symbols ordered by
electronegativity, and a decoder-only transformer of 9.96 million
parameters learns to write such sentences. It is trained on a broad corpus of compositions and then fine-tuned on a magnetic corpus, with seven known Ce-Co and Ce-Fe phases held out of both as controls.
Sampling is restricted to cerium with cobalt, iron, and copper.

Stage 2, CIF-LLaMA, is the 8-billion-parameter Llama 3
model~\cite{grattafiori2024llama} fine-tuned with low-rank
adapters~\cite{hu2022lora} on 1.8 million CIFs of the CrystaLLM
corpus~\cite{antunes2024crystal} (Methods). The prompt is the cell composition alone, the number of atoms of each element in one unit cell. Every integer multiple of the
reduced formula with 4 to 112 atoms is prompted. A generated CIF gives a space group and an asymmetric unit whose coordinates are rounded to four decimals. A multiplicity-checked reader
resolves each CIF into a full cell at its declared site multiplicities
(Methods), and four
criteria~\cite{antunes2024crystal} then define a valid structure: its
formula, site multiplicities, bond lengths, and space group must each
be consistent.

Stage 3 relaxes every valid structure with the universal potential MACE-MPA-0~\cite{batatia2024foundation} (Methods). It evaluates the formation energy of the relaxed structure against one fixed reference, the convex hull~\cite{ong2008phase} of the Ce-Co-Fe-Cu phases of the Materials Project (MP)~\cite{jain2013commentary}, which we call the MP hull. $\Delta E$ is the
energy above that hull.
Relaxed structures within 0.10~eV/atom of it, the window of
metastability common in generative
studies~\cite{gruver2024fine,zeni2025generative}, are grouped into distinct structures. A composition is read by its largest group of identical structures, through two numbers: the group's size, called its support, and its median $\Delta E$.

Stage 4, the magnetism screen, ranks one representative of every group by its net moment with SD-ChemGNN and MagSieve~\cite{wei2026sdchemgnn} (Methods). The shortlist is every representative ranked at or above CeFe$_2$, a known ferromagnet of the system, so that a known phase and not a chosen number sets its lower edge.

Stage 5 sends the shortlist to DFT in rank order, with the seven held-out phases as controls (Methods). DFT relaxes the atomic positions of every structure at the potential's cell and returns its $\Delta E$ on the MP hull and its magnetization. A full optimization of cell and positions follows for the final candidates.

In brief, the composition model recovers all seven held-out phases, and CIF-LLaMA writes a valid CIF for 94.5\% of 35,000 prompts taken from its test split. Where its training split holds no CIF of the composition, four in five of its valid CIFs have the known structure. After relaxation, 25,740 structures
from 441 compositions lie within the window, and the seven held-out
phases sit in their known types, at the hull or where the MP places
them. The magnetism screen
shortlists 371 of the 1,314 distinct structures. DFT on the whole shortlist reproduces the potential's energies to 0.011~eV/atom on average. Every one of the first 100 shortlisted structures and 90\% of all 371 reach the moment that CeFe$_2$ has in the same calculations (Results, ``DFT results'').

DFT confirms 313 structures in 159 compositions absent from the training corpora, within the window and with a net moment at or above CeFe$_2$'s. Thirteen of these compositions, whose largest groups hold at least 100 structures each, lie within 0.04~eV/atom of the hull. Five of the thirteen lie inside a solid solution that experiment has made~\cite{fartushna2018phase}, the two cobalt-rich 2:17 compositions at the hull among them. Neither generative model had seen these five compositions, so the five validate the two models against experiment. The other eight have no known phase at their composition, and they are the candidates this work proposes for synthesis and magnetic characterization. Beyond these candidates, the agreement of DFT with the potential and the screen shows that the two make large generative searches feasible for materials discovery. Here they reduced 167,823 valid structures to the shortlist of 371.

The Results report on the five stages in order, the Discussion reads the result for the route and for the system and states the limits of the work, and the Methods describe the stages in the same order.

\section{Results}

\subsection{The composition model and its candidate compositions}

The composition model's validation loss reached its minimum, 1.988 in the broad-corpus phase and 0.891 in fine-tuning, at epoch 10 in both phases
(Supplementary
Fig.~S1). Table~\ref{tab:complm-eval}
compares the broad-corpus and the fine-tuned model. Fine-tuning trades diversity for direction.
Uniqueness falls from 87.4\% to 63.9\%, and novelty against the magnetic corpus, the one reference for both models, from 97.0\% to 84.5\%. In return, the samples move toward the target chemistry, and the compositions of the Ce-Co-Fe-Cu system rise from 13 to 338, those with cerium from 8 to 94. Of the seven held-out phases, the
broad-corpus model recovers none and the fine-tuned model all seven.

\begin{table}[t]
\caption{The composition model on 100,000 evaluation samples each,
before and after fine-tuning, with compositions compared as reduced
formulas.}
\label{tab:complm-eval}
\centering
\begin{tabular}{lcc}
\toprule
 & Broad-corpus model & Fine-tuned model \\
\midrule
\multicolumn{3}{l}{\textit{Diversity}} \\
unique compositions & 87,390 (87.4\%) & 63,852 (63.9\%) \\
novelty against the magnetic corpus & 97.0\% & 84.5\% \\
\addlinespace
\multicolumn{3}{l}{\textit{Direction toward the target chemistry}} \\
unique rare-earth transition-metal compositions & 3,094 & 9,758 \\
unique Ce-containing compositions & 2,394 & 4,007 \\
unique Ce-Co-Fe-Cu compositions & 13 & 338 \\
held-out phases recovered & 0 of 7 & 7 of 7 \\
\bottomrule
\end{tabular}
\end{table}

\begin{figure}[tbp]
\centering
\includegraphics[width=\textwidth]{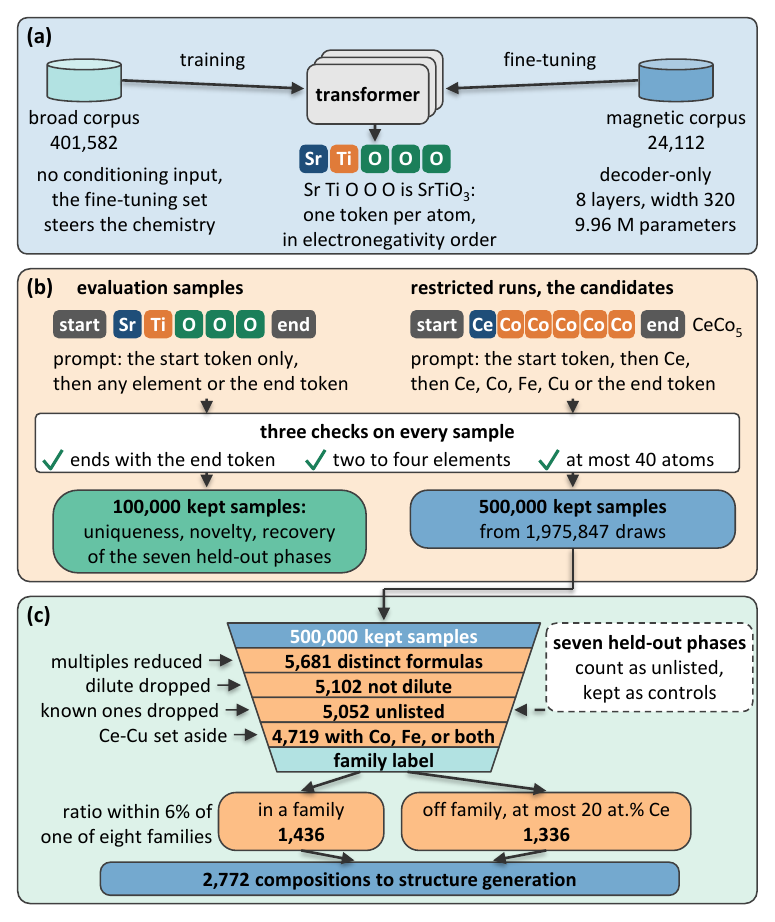}
\caption{From the training corpora to the compositions taken to structure
generation. (a) The composition model and its two training phases. (b) The two ways the model is sampled, the evaluation samples and the restricted runs, with the three checks applied to every sample. (c) The kept
samples of the restricted runs are cleaned, labeled by structure family, and
split into the two groups that form the selected compositions, 2,772 in all.
The seven held-out phases count as unlisted and are carried as controls.}
\label{fig:composition}
\end{figure}

The candidate compositions come from the restricted runs (Methods, Fig.~\ref{fig:composition}b),
cleaned in the four steps of Fig.~\ref{fig:composition}c. The 500,000
kept samples reduce to 5,681 distinct compositions of the Ce-Co-Fe-Cu
system (multiples reduced). Dropping 579 dilute compositions, with 85\% or more of their atoms on one element and outside every structure family of Table~\ref{tab:families}, leaves 5,102 (dilute dropped). Dropping the 50 present in a training corpus leaves 5,052 unlisted ones (known ones dropped). Unlisted means absent from both training corpora, not that a composition has never been made. Of the unlisted ones, 333 are Ce-Cu binaries and are set aside (Ce-Cu set
aside). The remaining 4,719 contain Co, Fe, or both and are the candidates, the seven held-out phases among them.

Of the 4,719 candidates, 1,436 match one of the eight families of Table~\ref{tab:families}, and 1,336 of the other 3,283 have at most 20 at.\% Ce. These 2,772 selected compositions (Methods, Fig.~\ref{fig:composition}c) comprise 153 binaries, 2,201 ternaries, and 418 quaternaries.

\begin{table}[t]
\caption{Structure families of the candidate compositions. Ratio: the
number of transition-metal atoms, copper included, per rare-earth
atom, with a composition assigned to the nearest family within 6\% of the value listed. Cell: the conventional cell of each structure type in atoms, which sets the recovery cells (Methods, ``Cell compositions and sampling''). Ce members: the known binary compounds of the
Ce-Co-Fe-Cu system in each family.}
\label{tab:families}
\centering
\footnotesize
\setlength{\tabcolsep}{3pt}
\begin{tabular}{@{}lllr>{\raggedright\arraybackslash}p{2.6cm}>{\raggedright\arraybackslash}p{2.2cm}l@{}}
\toprule
Family & Ratio & Structure type & Cell & Role & Ce members & Refs. \\
\midrule
1:5 & 5 & CaCu$_5$ & 6 & SmCo$_5$-type magnets, high uniaxial anisotropy & CeCo$_5$, CeCu$_5$ & \cite{buschow1977intermetallic,coey2010magnetism} \\
2:17 & 8.5 & Th$_2$Zn$_{17}$, Th$_2$Ni$_{17}$ & 57, 38 & Sm$_2$Co$_{17}$-type magnets, high remanence & Ce$_2$Co$_{17}$, Ce$_2$Fe$_{17}$ & \cite{buschow1977intermetallic,coey2010magnetism} \\
1:12 & 12 & ThMn$_{12}$ & 26 & high-iron target, needs a stabilizer (Ti, V, Mo) & none known & \cite{buschow1991permanent,gabay2018recent} \\
6:13:1 & 2.33 & Nd$_6$Fe$_{13}$X & 80 & ternary, X nonmagnetic, Cu an established X & none known & \cite{allemand1990new,weitzer1994magnetism,liu2023magnetic} \\
1:13 & 13 & NaZn$_{13}$ & 112 & cubic cage structure & none known & \cite{buschow1977intermetallic} \\
2:7 & 3.5 & Gd$_2$Co$_7$, Ce$_2$Ni$_7$ & 54, 36 & secondary phase & Ce$_2$Co$_7$ & \cite{buschow1977intermetallic} \\
1:3 & 3 & PuNi$_3$ & 36 & secondary phase & CeCo$_3$ & \cite{buschow1977intermetallic} \\
1:2 & 2 & MgCu$_2$ & 24 & cubic Laves phase & CeCo$_2$, CeFe$_2$ & \cite{buschow1977intermetallic} \\
\bottomrule
\end{tabular}
\end{table}

\subsection{CIF-LLaMA fine-tuning and the format check}

\begin{figure}[t]
\centering
\includegraphics[width=\textwidth]{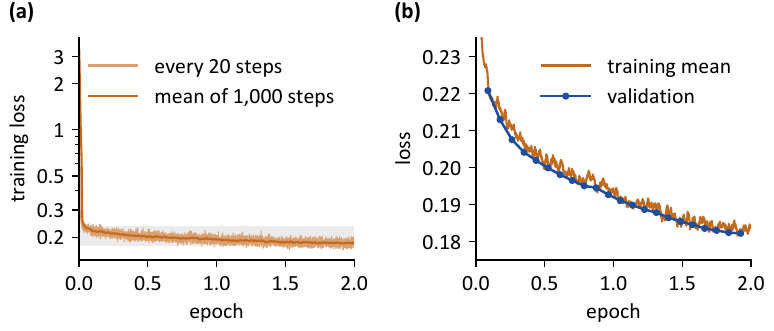}
\caption{Loss of CIF-LLaMA per training epoch. (a) Training loss at
every logging step, one per 20 optimizer steps, with its mean over
1,000 steps, on a logarithmic scale. The gray band marks the range of (b). (b) The band magnified: the same mean training loss on a linear scale, with the validation loss at the 22 evaluations, one per 5,000 steps.}
\label{fig:cifllama-training}
\end{figure}

This section checks CIF-LLaMA itself, by its training loss and by the format check, before the next section applies it to the selected compositions. The generator's validation loss fell from 0.221 at the first evaluation to 0.182 at the last and was still decreasing slowly (Fig.~\ref{fig:cifllama-training}). The
mean training loss over the last evaluation interval, 0.183, differs
from the validation loss by 0.001.

The format check (Methods) prompted the cell
compositions of 35,000 test-split CIFs. The reader resolved 34,940 of the 35,000 outputs (99.8\%), rebuilding every site at its declared multiplicity, and 33,083 of all outputs (94.5\%) pass the four validity criteria (Fig.~\ref{fig:validity}a). Most
of the failures are bond-length outliers, 1,583 CIFs (4.5\%). The other
three criteria together fail fewer than 220, and 61 CIFs are unparsable. For prompts of known structures, the generator therefore writes well-formed and self-consistent CIFs almost always.

Validity does not say whether a CIF has the structure of the test CIF that gave its prompt. By the matcher (Methods, ``Validity and structure-type comparison''), 80.9\% of the 9,058 valid CIFs whose reduced composition has no CIF in the training split have the structure of their own test CIF. For a composition the generator has not seen, four in five of its valid CIFs have the test structure. The generator therefore writes the known structure of a composition from the cell composition alone, without a CIF of that composition in its training. The selected compositions put it in that situation: apart from the seven held-out phases, carried as controls, none but CeCo$_{12}$ has a CIF of its composition in any split of CIF-LLaMA's data.

\subsection{Structure generation for the selected compositions}

The 2,772 selected compositions received 2,341,800 generated CIFs (Methods, ``Cell compositions and sampling''). The reader resolved 1,718,640 of them (73.4\%) and flagged the other 623,160 (26.6\%), which do not rebuild at their declared multiplicities. In 35.7\% of the resolved CIFs it merged the near-duplicate atoms that rounded coordinates produce, moving atoms by $4\times10^{-4}$~\AA{} at the median. The rounding fault (Methods, ``Reconstruction of generated CIFs'') is thus common in the generated CIFs and its repair small.

\begin{figure}[t]
\centering
\includegraphics[width=\textwidth]{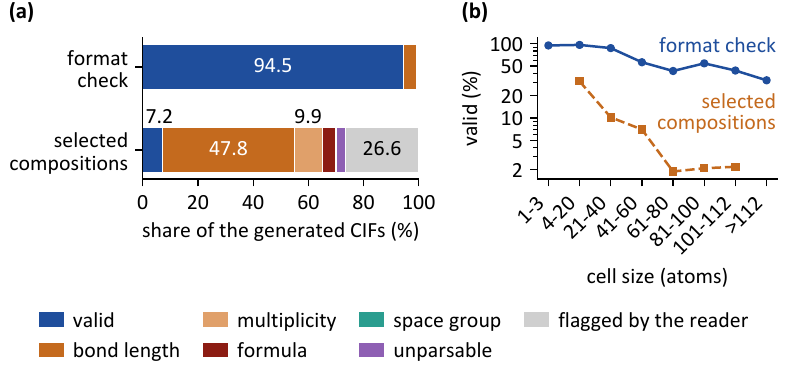}
\caption{Validity of the generated CIFs. (a) Where the CIFs go: the 35,000 CIFs of the format check and the 2,341,800 CIFs generated for the selected compositions, both described in Methods, by outcome, as shares of all CIFs of the set. A CIF is valid, or counted at the first validity criterion it fails, or unparsable, or flagged by the multiplicity-checked reader (Methods, ``Reconstruction of generated CIFs''). (b) Validity against the prompted cell size for the two sets,
as the share of the CIFs of each bin.}
\label{fig:validity}
\end{figure}

The lower bar of Fig.~\ref{fig:validity}a shows where these CIFs go, beside
the 35,000 of the format check in the upper bar, each counted at the first
validity criterion it fails, in the order given in Methods. The bond-length criterion takes by
far the most, 1,119,691 CIFs (47.8\%). Of the 2,341,800 CIFs generated for the
selected compositions, 167,823 (7.2\%) are valid, against 94.5\% of the
35,000 CIFs of the format check.

Validity falls with cell size in both sets (Fig.~\ref{fig:validity}b, Supplementary Tables~S2 and~S3). In the format check it falls from 96.6\% for cells of 4 to 20 atoms to between 43\% and 56\% for cells of 41 to 112 atoms, and the fall occurs at the bond-length criterion. For the selected compositions it falls from 31.2\% at 4 to 20 atoms to about 2\% above 60 atoms, and the fall occurs at the validity criteria. Two things cause the fall. The bond-length criterion fails a CIF on any one bond out of range, and the number of bonds grows with the atom count. Large
cells are also rare in the training corpus, of which the test-split CIFs
are a random sample: 30,136 of the 35,000 have 4 to 20 atoms and 901 have
more than 40.

At every cell size, validity is lower for the selected compositions than in
the format check. This gap has its own cause, the prompts. The prompts of the format check are the cell compositions of known
structures, six in ten of which occur in training with another space group.
Such a prompt asks for a structure that exists, at its own cell size, and
mostly of a composition seen in training. The selected compositions are prompted at every multiple of their formula unit, and the generator has seen almost none of them (see the previous section). Such a
prompt asks for an unseen composition at a cell size set by the rule given in Methods, not by any known structure. An unseen composition alone lowers validity little: in the format check it is 91.8\% for compositions absent from the training split, against 95.6\% for the others.

\subsection{Relaxation of the valid structures}

All 167,823 valid structures were relaxed under the protocol given in Methods, in 156.8 GPU-hours. The relaxation
converged for 161,378 of them (96.2\%). The 6,445 that did not converge within the step
limit keep their last energy, an upper bound on their relaxed energy, and
carry a flag. The relaxation releases 0.253~eV/atom at the median and
0.88~eV/atom at the 90th percentile. Every energy in this paper is taken
after relaxation.

On the MP hull, $\Delta E$ of the relaxed structures is
$+0.263$~eV/atom at the median, $+0.066$ at the 10th percentile, and
$+0.585$ at the 90th. The window (Methods, ``Formation energy and the MP hull'') holds
25,740 structures (15.3\%) from 441 of the 2,772 compositions, 113 of the
structures unconverged. The share within the window is 7\% to 33\% in the eight
families and 2.7\% among the off-family compositions.

The structures within the window moved little. At the median over the 25,740, the relaxation releases 0.024~eV/atom, the largest displacement of an atom in a cell is 0.09~\AA{}, and the volume changes by $-2.4$\%. The changes
shrink with the size of the group, to 0.016~eV/atom and 0.07~\AA{} for the
groups of at least 100 members and to 0.010~eV/atom and 0.03~\AA{} for the ten groups of the held-out phases (see the next section). The singletons, structures that match no other, are the exception, at 0.66~eV/atom and 1.3~\AA{}. Where the generator converges on a
structure, it writes that structure close to the potential's minimum, and the
relaxation refines the geometry and keeps the structure type (see the next two sections).

\subsection{Calibration against known phases and DFT}

Three checks calibrate the energies and the reading that follow. The potential is an existing tool, but its error must be measured where this work uses it, on the MP's scale and on generated structures. The first two checks measure it, against the MP's own phases and against DFT at the same cells. The third passes the seven held-out phases through generation and relaxation, and shows how a known phase appears in the reading.

First, all 53 MP entries of the Ce-Co-Fe-Cu system within
0.10~eV/atom of the MP hull were relaxed with the potential from their
MP geometries, under the protocol given in Methods (Table~\ref{tab:potcheck}). The potential was trained on the MP's relaxation trajectories, so this check measures its fit to known phases. The compounds moved little. Over all 53 entries, the
potential's formation energies differ from the MP values by
0.015~eV/atom in mean absolute value, 0.010~eV/atom below them on
average. No correction is applied.

\begin{table}[t]
\caption{The potential against the 53 MP entries of the Ce-Co-Fe-Cu system within 0.10~eV/atom of the MP hull, relaxed from their MP geometries. For each set of entries, the columns give the median and the 90th percentile of the largest atomic displacement, of the magnitude of the volume change, and of the energy released. The last two give the mean absolute and the mean difference of the potential's formation energy from the MP value.}
\label{tab:potcheck}
\centering
\footnotesize
\setlength{\tabcolsep}{3.5pt}
\begin{tabular}{lrrrrrrrrr}
\toprule
  & & \multicolumn{2}{c}{Displacement} & \multicolumn{2}{c}{Volume} & \multicolumn{2}{c}{Released} & \multicolumn{2}{c}{$E_{\mathrm{f}}$ difference} \\
 & & \multicolumn{2}{c}{(\AA)} & \multicolumn{2}{c}{(\%)} & \multicolumn{2}{c}{(eV/atom)} & \multicolumn{2}{c}{(eV/atom)} \\
\cmidrule(lr){3-4} \cmidrule(lr){5-6} \cmidrule(lr){7-8} \cmidrule(lr){9-10}
Entries & $n$ & median & 90th & median & 90th & median & 90th & mean abs. & mean \\
\midrule
All & 53 & 0.002 & 0.050 & 2.1 & 5.6 & 0.004 & 0.018 & 0.015 & $-0.010$ \\
Elemental & 19 & 0.000 & 0.050 & 3.4 & 5.7 & 0.013 & 0.051 & 0.016 & $-0.012$ \\
Compounds & 34 & 0.013 & 0.049 & 1.9 & 4.7 & 0.003 & 0.011 & 0.014 & $-0.008$ \\
Ce compounds & 22 & 0.022 & 0.054 & 1.3 & 3.8 & 0.002 & 0.009 & 0.015 & $-0.013$ \\
\bottomrule
\end{tabular}
\end{table}

Second, on the 374 structures of the DFT set (see ``DFT results''), DFT at the same cells differs from the potential by 0.011~eV/atom in mean absolute value. This check measures the potential's transfer to generated structures. Every energy below therefore carries a bar of 0.02~eV/atom, the larger of the two differences, 0.015 against the MP and 0.011 against DFT, rounded up. The 90th percentile of the absolute difference from DFT is 0.022~eV/atom, and 1.3\% of the DFT set differs by more than two bars. A composition within two bars of the hull, 0.04~eV/atom, may lie on the hull within the accuracy of the potential.

Third, the seven held-out phases passed through generation and
relaxation like every other selected composition.
Table~\ref{tab:heldout} lists their largest groups at the conventional
cells of their structure types, ten groups in all, since three phases
have two polymorphs. The phases were held out of the composition model's corpora, not of CIF-LLaMA's data. Eight of their ten known structures are training CIFs of CIF-LLaMA, and the other two, CeCo$_2$ and Ce$_2$Co$_7$ in the Gd$_2$Co$_7$ type, are not (Methods, ``Compositions selected for structure generation''). In every case the generator converged on the
known type. Of the 200 CIFs prompted at each cell, 173 to 200 relax to one structure, which matches the MP structure of the phase in the structure-type comparison (Methods) with normalized displacements of 0.000 to 0.014.

\begin{table}[t]
\caption{The seven held-out phases after relaxation. Each row is the largest group of identical relaxed structures at one conventional cell of the phase's structure type. Members counts its structures among the 200 CIFs of the cell. $\Delta E$ is the group's median on the MP hull from the potential (eV/atom, bar 0.02), $\Delta V$ the volume of its representative against the MP structure, and $\Delta E_{\mathrm{DFT}}$ the representative's $\Delta E$ from DFT at the same cell (see ``DFT results''). The CeCo$_2$ group
includes one structure generated at 36 atoms. Ce$_2$Co$_7$ at 54 atoms
was not in the DFT set.}
\label{tab:heldout}
\centering
\footnotesize
\setlength{\tabcolsep}{4pt}
\begin{tabular}{llrlrrrr}
\toprule
Phase & Type & Cell & Space group & Members & $\Delta E$ & $\Delta V$ (\%) & $\Delta E_{\mathrm{DFT}}$ \\
\midrule
CeCo$_5$ & CaCu$_5$ & 6 & $P6/mmm$ & 200 & $+0.011$ & $-0.8$ & $-0.032$ \\
Ce$_2$Co$_{17}$ & Th$_2$Zn$_{17}$ & 57 & $R\bar{3}m$ & 193 & $-0.007$ & $-1.3$ & $-0.009$ \\
Ce$_2$Co$_{17}$ & Th$_2$Ni$_{17}$ & 38 & $P6_3/mmc$ & 200 & $-0.005$ & $-0.6$ & $-0.006$ \\
Ce$_2$Fe$_{17}$ & Th$_2$Zn$_{17}$ & 57 & $R\bar{3}m$ & 173 & $+0.045$ & $+1.5$ & $+0.039$ \\
Ce$_2$Fe$_{17}$ & Th$_2$Ni$_{17}$ & 38 & $P6_3/mmc$ & 200 & $+0.045$ & $-0.8$ & $+0.039$ \\
Ce$_2$Co$_7$ & Gd$_2$Co$_7$ & 54 & $R\bar{3}m$ & 200 & $+0.000$ & $-0.5$ & -- \\
Ce$_2$Co$_7$ & Ce$_2$Ni$_7$ & 36 & $P6_3/mmc$ & 200 & $+0.000$ & $-0.6$ & $+0.005$ \\
CeCo$_3$ & PuNi$_3$ & 36 & $R\bar{3}m$ & 200 & $-0.002$ & $-1.1$ & $+0.004$ \\
CeCo$_2$ & MgCu$_2$ & 24 & $Fd\bar{3}m$ & 201 & $-0.009$ & $+3.0$ & $+0.002$ \\
CeFe$_2$ & MgCu$_2$ & 24 & $Fd\bar{3}m$ & 200 & $+0.010$ & $-5.2$ & $+0.006$ \\
\bottomrule
\end{tabular}
\end{table}

After relaxation the groups sit at the hull within one bar, except
Ce$_2$Fe$_{17}$ at $+0.045$~eV/atom in both polymorphs, where the MP
places its own entries. DFT at the same cells places the nine computed structures within two bars of the hull (Table~\ref{tab:heldout} and ``DFT results''). Every phase also returns structures at
other cells, and in every phase the group of the known type has the lowest $\Delta E$. A
reproduced known phase thus reaches full or nearly full support at its
conventional cell, in its known type, and at the hull within one bar or, as Ce$_2$Fe$_{17}$, where the MP places it. This calibrates the reading defined in Methods.

The potential makes no statement about
stability. It selects what is worth computing with DFT.

\subsection{Distinct structures}

The grouping (Methods, ``Reading a composition from its relaxed structures'') reduces the 25,740 structures within the window, the near-hull structures, to 1,314 distinct relaxed structures, because the generator converges. Of the 1,314 groups, 723 are singletons. Seventy-one of the 441 compositions reach a support of at least 100, the top tier (Methods): 64 unlisted compositions and the seven held-out phases (Supplementary Table~S1). From the relaxation on, the counts of unlisted compositions leave out the seven held-out phases, which are known phases.

The structure-type comparison (Methods) was run on the representatives of the 1,126 groups of family compositions. A representative is the member of a group closest to its other members. It is compared with a template, an MP structure of its family's type. Of the 1,126 representatives, 298 match their family's type, with normalized displacements of 0.014 at
the median. The match rate rises with the size of the group, from
10\% of the singletons to 83\% of the groups of at least 100 members.
The match rate also depends on the kind of cell. It is 62\% at the recovery cells, the conventional cells of the family's type and their multiples, against 2\% at the other cells, the discovery cells (Methods, ``Cell compositions and sampling'').
What the generator returns consistently is therefore the family type.

On the held-out phases the comparison shows that the generator returns known structures (see the previous section). On the unlisted compositions it places
55 of the 61 top-tier family candidates in a structure type of
Table~\ref{tab:families}, and the other six in structures that no
template covers. Of the 55, 28 are in the CaCu$_5$, Th$_2$Zn$_{17}$,
and Th$_2$Ni$_{17}$ types of the established magnets and 7 in the
ThMn$_{12}$ type pursued for high-iron magnets. A match names a candidate's structure type and says nothing about its stability, which the DFT energies test (see ``DFT results''). Every representative, matched or not,
enters the magnetism screen of the next section.

\subsection{Magnetism screen and shortlist}

The screen ranked the 1,314 representatives of the previous section, one for each distinct near-hull structure, in the three steps given in Methods. The first step scored them, together with all 25,740 near-hull structures, with SD-ChemGNN in the undecorated mode, which predicts the moment of the bare structure with no spin configuration written on its sites. Within the groups of at least ten members, the standard deviation of the predictions is 0.002~$\mu_{\mathrm{B}}$ per atom at the median, so a group is read by its representative.

For the held-out phases the screen predicts within 0.13~$\mu_{\mathrm{B}}$ per atom of the MP's values for rhombohedral Ce$_2$Co$_{17}$, CeCo$_5$, CeFe$_2$, and CeCo$_3$. The MP entries of all seven phases are in SD-ChemGNN's training split, so this agreement measures the screen's fit to known phases, not its transfer to unseen ones. For Ce$_2$Fe$_{17}$ it predicts 1.55 where the MP holds 1.9 to 2.2. Its training labels are capped at 30~$\mu_{\mathrm{B}}$ per formula unit~\cite{wei2026sdchemgnn}, which is 1.58 per atom for Ce$_2$Fe$_{17}$, so the screen compresses the top of the scale. For CeCo$_2$ it predicts 0.72 where the MP's entry carries no moment. Its training split holds 16 other cubic Laves phases $A$Co$_2$, and 15 of them carry a net moment, 0.68~$\mu_{\mathrm{B}}$ per atom at the median. The screen thus gives CeCo$_2$ the moment of its family.

The second step ranked the representatives with MagSieve. Its score is the smaller of the undecorated prediction and the prediction for one selected spin configuration, so it can only lower a score. It lowered the score of 761 representatives, by 0.07~$\mu_{\mathrm{B}}$ per atom at the median. The third step cut the shortlist at the yardstick, CeFe$_2$, which ranks 371st with a MagSieve score of 0.994~$\mu_{\mathrm{B}}$ per atom. The shortlist is the 371
representatives ranked at or above it, from 179 compositions, of which
175 are unlisted and four are held-out phases. Of the 371, 173 are the largest group of their composition and 125 are singletons. The held-out phases rank in the order of their DFT moments (Fig.~\ref{fig:dft}b), Ce$_2$Fe$_{17}$, Ce$_2$Co$_{17}$, and CeCo$_5$ above the yardstick and Ce$_2$Co$_7$, CeCo$_3$, and CeCo$_2$ below it. Five other groups of CeFe$_2$ also rank above the yardstick.

MagSieve changes the membership of the list little. The undecorated
prediction alone shortlists 373 representatives, 369 of them in the
MagSieve list, and the two rankings agree with a Spearman correlation of 0.97. MagSieve's effect is on the order inside the list, which DFT tests in the next section.

The DFT set (Methods) is the shortlist in rank
order, $N = 1$ to 371, followed by the three held-out phases below the
yardstick, $N = 372$ to 374, 374 structures of 182 compositions (see the next section). Table~\ref{tab:shortlist} lists the
first 20 unlisted compositions of the shortlist, each by its best-ranked
representative. All contain iron, 15 of the 20 more iron than cobalt, and many of their representatives come from small groups. Of the 64 unlisted top-tier compositions, 36 have
their largest group in the shortlist (Supplementary
Table~S1).

Table~\ref{tab:shortlist} ranks by the MagSieve score alone, while the candidates of Table~\ref{tab:dftcand} are read by support, and the next section relates the two tables.

\begin{table}[t]
\caption{The first 20 unlisted compositions of the shortlist in rank order, each by its best-ranked representative. Rank is the representative's MagSieve rank. Family is that of Table~\ref{tab:families}, or none for an off-family composition. Cell is the cell of the ranked group in atoms, space group that of its representative, and members its number of identical relaxed structures. Support is the number of members of the composition's largest group. $\Delta E$ is the group's median on the MP hull from the
potential in eV/atom. $\mu$ is the undecorated moment per atom of the
representative. Score is its MagSieve score, the lower of $\mu$ and the moment of
the spin configuration MagSieve selects, both in $\mu_{\mathrm{B}}$ per atom (Methods). $\mu_{\mathrm{DFT}}$ is the DFT
moment per atom of the same representative at the potential's cell (see ``DFT results''). The asterisk marks the
composition also in Table~\ref{tab:dftcand} and Fig.~\ref{fig:structures}a,
the dagger the one also in Fig.~\ref{fig:structures}f.}
\label{tab:shortlist}
\centering
\footnotesize
\setlength{\tabcolsep}{4pt}
\begin{tabular}{rllrlrrrrrr}
\toprule
Rank & Composition & Family & Cell & Space group & Members & Support & $\Delta E$ & $\mu$ & Score & $\mu_{\mathrm{DFT}}$ \\
\midrule
1 & Ce$_2$Fe$_7$Cu & none & 90 & $R\bar{3}m$ & 2 & 2 & $+0.087$ & 2.90 & 2.90 & 1.37 \\
2 & Ce$_2$Fe$_7$Co & none & 90 & $R\bar{3}m$ & 1 & 1 & $+0.070$ & 2.89 & 2.89 & 1.53 \\
3 & CeFe$_4$Co & 1:5 & 36 & $P6_3/mmc$ & 2 & 156 & $+0.099$ & 3.24 & 2.80 & 1.56 \\
4 & CeFe$_9$Co$_2${}$^{\dagger}$ & none & 48 & $I4_1/amd$ & 98 & 98 & $+0.093$ & 2.42 & 2.42 & 2.05 \\
6 & CeFe$_{10}$Co$_2${}$^{\ast}$ & 1:12 & 52 & $Cmcm$ & 3 & 188 & $+0.063$ & 2.22 & 2.19 & 2.02 \\
9 & CeFe$_{11}$Co & 1:12 & 26 & $Imm2$ & 41 & 41 & $+0.057$ & 2.18 & 2.16 & 1.97 \\
10 & CeFe$_{11}$Cu & 1:12 & 26 & $Imm2$ & 31 & 31 & $+0.071$ & 2.14 & 2.14 & 1.85 \\
14 & CeFe$_8$Co$_4$ & 1:12 & 26 & $I4/mmm$ & 37 & 37 & $+0.052$ & 2.11 & 2.01 & 1.92 \\
15 & CeFe$_{10}$Cu$_2$ & 1:12 & 26 & $Immm$ & 186 & 186 & $+0.079$ & 1.96 & 1.96 & 1.66 \\
16 & CeFe$_7$Co$_5$ & 1:12 & 26 & $Imm2$ & 58 & 58 & $+0.049$ & 1.99 & 1.94 & 1.86 \\
17 & CeFe$_{10}$CoCu & 1:12 & 26 & $Imm2$ & 1 & 17 & $+0.088$ & 1.93 & 1.93 & 1.81 \\
19 & CeFe$_2$Co$_3$ & 1:5 & 18 & $P6/mmm$ & 3 & 203 & $+0.088$ & 2.77 & 1.91 & 1.28 \\
22 & CeFe$_6$Co$_6$ & 1:12 & 13 & $P6/mmm$ & 78 & 99 & $+0.094$ & 1.94 & 1.87 & 1.80 \\
23 & CeFe$_7$Co$_4$Cu & 1:12 & 26 & $Imm2$ & 20 & 20 & $+0.055$ & 1.93 & 1.86 & 1.73 \\
24 & CeFe$_{13}$ & 1:13 & 112 & $Fm\bar{3}c$ & 200 & 200 & $+0.096$ & 1.93 & 1.85 & 2.16 \\
29 & CeFe$_5$Co$_7$ & 1:12 & 26 & $Imm2$ & 2 & 2 & $+0.047$ & 1.85 & 1.82 & 1.72 \\
32 & Ce$_2$Fe$_{11}$ & none & 26 & $P4_2/mnm$ & 2 & 2 & $+0.094$ & 1.91 & 1.79 & 1.69 \\
33 & CeFe$_6$Co$_7$ & 1:13 & 28 & $Cm$ & 1 & 1 & $+0.092$ & 1.82 & 1.76 & 1.78 \\
34 & CeFe$_4$Co$_8$ & 1:12 & 26 & $I4/mmm$ & 19 & 177 & $+0.029$ & 1.81 & 1.76 & 1.66 \\
37 & Ce$_2$Fe$_{14}$Co & none & 68 & $P4_2/mnm$ & 1 & 1 & $+0.093$ & 1.72 & 1.72 & 1.89 \\
\bottomrule
\end{tabular}
\end{table}

\subsection{DFT results}

All 374 structures of the DFT set were computed under the protocol given in Methods, the nine control structures of the seven
held-out phases among them, and every run converged.

\paragraph{The structures keep their types.}
At the fixed cells the atoms moved little, 0.028~\AA{} at the median of the largest displacement in a cell. By the matcher (Methods, ``Validity and structure-type comparison''), 372 of the 374 structures keep their type. The two that change, singletons of CeFe$_2$Co$_3$ and
CeFe$_2$ at the edge of the window, are not the representatives of their
compositions. The largest groups of both compositions keep their types.

\begin{figure}[t]
\centering
\includegraphics[width=\textwidth]{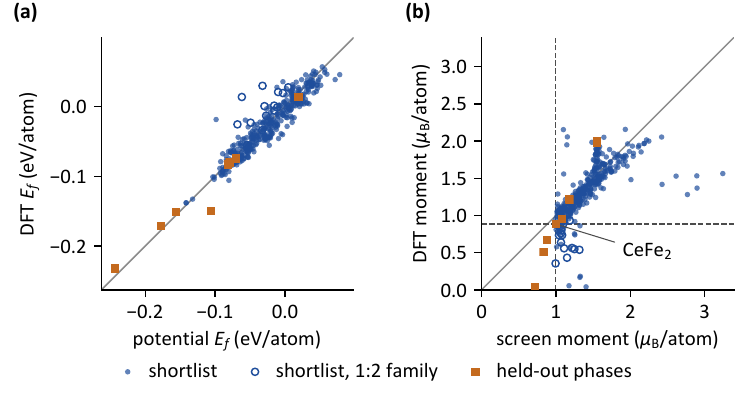}
\caption{DFT against the potential and the screen on the 374
structures of the DFT set. (a) The DFT formation energy against the
potential's at the same cell, with the line of equality. (b) The DFT moment per atom against the undecorated SD-ChemGNN prediction, with the line of equality. The dashed lines mark the yardstick, CeFe$_2$, by
its DFT value (horizontal) and its screen value (vertical). The nine
control structures of the seven held-out phases are the orange
squares and the shortlisted structures of the 1:2 family the open
circles.}
\label{fig:dft}
\end{figure}

\paragraph{The energies agree with the potential's.}
At the same cells DFT reproduces the potential's formation energies to
0.011~eV/atom in mean absolute value, the second check of ``Calibration against known phases and DFT'' (Fig.~\ref{fig:dft}a). DFT and the
potential also rank the structures by formation energy in nearly the
same order, with a Spearman correlation of 0.94.
Against the MP, DFT agrees to 0.006~eV/atom for the held-out Ce$_2$Fe$_{17}$, CeFe$_2$, and CeCo$_2$. For the other four, CeCo$_5$, Ce$_2$Co$_{17}$, CeCo$_3$, and Ce$_2$Co$_7$, it lies 0.02 to 0.06~eV/atom below the MP, as the potential does. This difference likely stems in part from the MP's mixed PBE/r$^2$SCAN scheme, which differs from the full adoption of PBE~\cite{perdew1996generalized} in this work. DFT keeps
342 of the 371 shortlisted structures (92\%) within the window. The
share rises with support, from 86\% at a support of 1 to 94\% at a
support of at least 10, which is consistent with the reading rule given in Methods.

\paragraph{The moments agree with the screen's.}
The DFT moment per atom is 0.95 of the SD-ChemGNN prediction at the
median, and the two order the 374 structures with a Spearman
correlation of 0.86 (Fig.~\ref{fig:dft}b). The screen errs most at the top, in both directions. It compresses the largest DFT moments, as for Ce$_2$Fe$_{17}$ (see ``Magnetism screen and shortlist''). Yet the three highest-ranked structures of Table~\ref{tab:shortlist}, on groups of one or two members, carry 2.9 to 3.2~$\mu_{\mathrm{B}}$ per atom by the screen and only 1.4 to 1.6 by DFT. A high score on a small group thus ranks
a structure but does not measure its moment.

The controls set the scale. Their moments agree with the MP's or lie up to 28\% below them per atom, apart from the hexagonal Ce$_2$Co$_{17}$ and Ce$_2$Co$_7$, whose MP entries are low-moment solutions. Ce$_2$Fe$_{17}$ carries 2.0~$\mu_{\mathrm{B}}$ per atom in both polymorphs. CeCo$_2$ carries 0.04~$\mu_{\mathrm{B}}$ per atom, in line with the MP's nonmagnetic entry and with experiment, where it is a superconductor at low temperature~\cite{smith1967superconductivity}. In experiment CeCo$_3$ is a Pauli paramagnet, and Ce$_2$Co$_7$ orders ferromagnetically only below 50~K~\cite{pandey2018borderline,buschow1980magnetic}. Semilocal functionals such as PBE overstate the moments of metals near the onset of itinerant magnetism~\cite{aguayo2002itinerant,mazin2004spin}. The yardstick CeFe$_2$ carries 0.89~$\mu_{\mathrm{B}}$ per
atom in this run, against 1.02 in the MP, and every moment below is compared with this run's value.

\paragraph{Nine in ten shortlisted structures reach the yardstick.}
The precision of the screen (Methods) is 100\% over the first
100 structures of the shortlist and 90\% over all 371, per structure
(335 of 371) and per composition (161 of 179). At the MP's value for
CeFe$_2$, 1.02~$\mu_{\mathrm{B}}$ per atom, the precision is 83\% per structure (309 of 371) and still 100\% over the first 100, and every composition of Table~\ref{tab:dftcand} stays above that value. The 1:2 family is where the screen is weakest. It holds 12 of the 36 structures below the yardstick, and
none of its shortlisted structures reaches 1.0~$\mu_{\mathrm{B}}$ per
atom, against predictions of 1.09 at the median. The control CeCo$_2$, which the screen ranked below the yardstick, is the extreme case, at 0.72 by the screen and 0.04 by DFT. Every shortlisted
structure of the 1:12, 1:13, and 2:17 families reaches the
yardstick.

MagSieve's demotions point the right way. By DFT, the 180 shortlisted representatives whose score MagSieve lowered reach 0.92 of their undecorated prediction at the median, against 0.99 for the other 191
(Mann-Whitney $p = 4\times10^{-16}$). The MagSieve score orders the
DFT moments with a Spearman correlation of 0.88, against 0.86 for the
undecorated prediction.

\paragraph{Thirteen compositions lie near the hull.}
DFT confirms 313 of the shortlisted structures, in 159 unlisted compositions, within the window and at or above the yardstick. Of the 36 unlisted top-tier compositions whose largest group is in the shortlist (see ``Magnetism screen and shortlist''), DFT places 13 within two bars of the hull (Table~\ref{tab:dftcand}), each read by the representative of its largest group. Each of the 13 representatives matches its family's type (see ``Distinct structures''). All reach the yardstick, from 1.05~$\mu_{\mathrm{B}}$
per atom for Ce$_2$Co$_{15}$Cu$_2$, the only one with copper, to 1.93
for CeFe$_{10}$Co$_2$ at the fixed cell.

Two cobalt-rich 2:17 compositions lie at the hull. DFT places Ce$_2$FeCo$_{16}$ and Ce$_2$Fe$_2$Co$_{15}$ 0.011 and 0.008~eV/atom below the MP hull, level with this run's Ce$_2$Co$_{17}$ at 0.009 below it. On a hull where this run's nine controls replace the MP
entries of the held-out compositions, nothing lies below it, and the two sit 0.01~eV/atom above it, as Ce$_2$Co$_{17}$ does.

\begin{figure}[t]
\centering
\includegraphics[width=\textwidth]{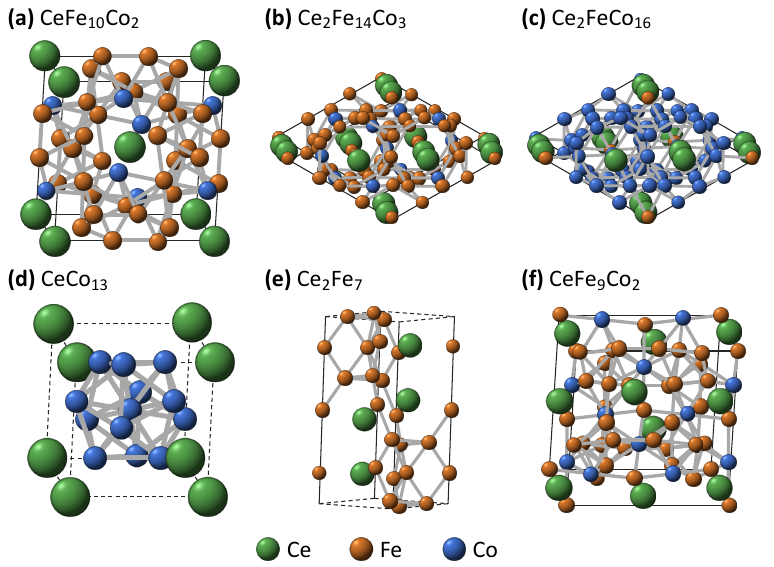}
\caption{Six candidate structures of the DFT set, as relaxed by DFT at the potential's cell, with the shortest transition-metal contacts drawn. (a) CeFe$_{10}$Co$_2$, ThMn$_{12}$ type ($Immm$, 26 atoms), the cell viewed along $a$. (b) Ce$_2$Fe$_{14}$Co$_3$, Th$_2$Zn$_{17}$ type ($R\bar{3}m$, 57 atoms), and (c) Ce$_2$FeCo$_{16}$, Th$_2$Zn$_{17}$ type ($R3m$, 57 atoms), the hexagonal cells viewed along [001]. (d) CeCo$_{13}$, NaZn$_{13}$ type ($Fm\bar{3}c$, 112 atoms), one Co-centered Co$_{12}$ icosahedron with its eight Ce neighbors, the central eighth of the cell (dashed). (e) Ce$_2$Fe$_7$, Ce$_2$Ni$_7$ type ($P6_3/mmc$, 36 atoms), half the cell along $c$, between the dashed planes at $z = 1/4$ and $3/4$, viewed along [110]. (f) CeFe$_9$Co$_2$, BaCd$_{11}$ type ($I4_1/amd$, 48 atoms), the cell viewed along [001]. Each view is tilted 9 to 22$^{\circ}$ from its axis. The DFT values of (a) to (e) are in
Table~\ref{tab:dftcand} and those of (f) in the text.}
\label{fig:structures}
\end{figure}

Fig.~\ref{fig:structures} draws six candidates. Five are from Table~\ref{tab:dftcand} and show four of its five families. CeFe$_{10}$Co$_2$ and Ce$_2$Fe$_{14}$Co$_3$ carry the two largest moments of the table, in the ThMn$_{12}$ and Th$_2$Zn$_{17}$ types. CeCo$_{13}$ and Ce$_2$Fe$_7$ are its only 1:13 and 2:7 members, in the NaZn$_{13}$ and Ce$_2$Ni$_7$ types. Ce$_2$FeCo$_{16}$, the lowest in $\Delta E$ of the 13, draws the Th$_2$Zn$_{17}$ type again. Where a composition carries a substituent, the substituent orders on one site. The sixth, CeFe$_9$Co$_2$, rank 4 in Table~\ref{tab:shortlist}, is not in Table~\ref{tab:dftcand}, since its support of 98 falls short of the top tier and it lies 0.062~eV/atom above the hull. Its DFT moment, 2.05~$\mu_{\mathrm{B}}$ per atom, is the largest among the 69 confirmed off-family structures, which lie in 48 compositions. Its 48-atom structure is the BaCd$_{11}$ type (MP entry mp-31216), which no family template covers and on which five 1:11 compositions of the shortlist converge. Three of the five, CeFeCo$_{10}$, CeCo$_{10}$Cu, and CeFe$_2$Co$_9$, lie within two bars of the hull by DFT, at 0.002, 0.011, and 0.019~eV/atom. Their moments are 1.41, 1.19, and 1.43~$\mu_{\mathrm{B}}$ per atom, above that of CeFe$_2$. Their supports of 15, 28, and 92 fall short of the top tier, so they are not in Table~\ref{tab:dftcand}.

\paragraph{Five validate the two generative models, and eight are proposed.}
The five iron-cobalt 2:17 compositions of Table~\ref{tab:dftcand}, marked by an asterisk, lie inside a solid solution that experiment has made. Ce$_2$(Co,Fe)$_{17}$ is a continuous solid solution of the rhombohedral Th$_2$Zn$_{17}$ type at 900~$^{\circ}$C~\cite{fartushna2018phase}. Alloys with one to ten iron atoms per formula were made as single phases of that type, and their magnetization rises with the iron content~\cite{fujii1982magnetic}.

Neither generative model had seen these five compositions. They are absent from the corpora of the composition model, and no split of CIF-LLaMA's data holds a CIF of any of them (see ``CIF-LLaMA fine-tuning and the format check''). The series itself is not new to the models. The composition model had seen two other members, Ce$_2$Fe$_{12}$Co$_5$ and Ce$_2$Fe$_{16}$Co. CIF-LLaMA had seen Ce$_2$Fe$_{12}$Co$_5$ and the binaries Ce$_2$Co$_{17}$ and Ce$_2$Fe$_{17}$, the binaries in both structure types of the family (Methods, ``Compositions selected for structure generation'').

For each of the five, CIF-LLaMA wrote both types, the rhombohedral one at the 57-atom cell and the hexagonal one at the 38-atom cell, in groups of 99 to 199 structures. For four of the five, the largest group is the rhombohedral one, the type of the alloys. For Ce$_2$Fe$_5$Co$_{12}$ it is the hexagonal one. In all five, DFT places the two types within 0.004~eV/atom of each other, far inside the bar of 0.02~eV/atom. The route therefore does not decide which of the two types a composition takes. Within the measured range, the DFT moments rise with the iron content as the measured magnetization does, from 1.22~$\mu_{\mathrm{B}}$ per atom for Ce$_2$Co$_{17}$ to 1.46 for Ce$_2$Fe$_5$Co$_{12}$. Ce$_2$Fe$_{14}$Co$_3$, beyond that range, continues the rise at 1.89.

The five thus validate the two generative models. Given a few members of a series, the models returned further members that experiment has made. The validation covers the composition and the structure type.

The other eight have no known phase at their composition. Seven belong to the 1:12, 1:13, 1:3, and 2:7 families, and no phase of their composition appears in the section of the Ce-Co-Fe system measured at 900~$^{\circ}$C~\cite{fartushna2018phase}. The eighth, Ce$_2$Co$_{15}$Cu$_2$, is a copper-substituted Ce$_2$Co$_{17}$ with two copper atoms per formula. Experiment has made the alloy with one copper atom, Ce$_2$Co$_{16}$Cu, in the hexagonal Th$_2$Ni$_{17}$ type~\cite{fujii1982magnetic}, a composition that both models had seen. In that study the copper alloys stayed single phase only up to one copper atom per formula. The largest group of Ce$_2$Co$_{15}$Cu$_2$ has the same hexagonal type. The eight lie 0.01 to 0.04~eV/atom above the hull, so this work proposes them for synthesis as metastable phases.

\begin{table}[t]
\caption{The unlisted top-tier compositions (support of at least 100) that DFT places within two bars (0.04~eV/atom) of the MP hull. Each is read by the representative of its largest group, and the rows are ordered by the DFT $\Delta E$ at the fixed cell. Rank is the representative's MagSieve rank. Cell, space group,
and support are those of the largest group. Before DFT, $\Delta E$
is the group's median from the potential and $\mu$ the screen's
undecorated moment of the representative. The DFT columns give the representative's values with the cell fixed at the potential's and after the full optimization of cell and positions (Methods).
$\Delta E$ is on the MP hull in eV/atom and $\mu$ per atom in
$\mu_{\mathrm{B}}$. An asterisk marks the five compositions inside a solid solution that experiment has made.}
\label{tab:dftcand}
\centering
\footnotesize
\setlength{\tabcolsep}{3pt}
\begin{tabular}{llrrlrrrrrrr}
\toprule
 & & & & & & \multicolumn{2}{c}{Before DFT} & \multicolumn{2}{c}{DFT, fixed cell} & \multicolumn{2}{c}{DFT, full} \\
\cmidrule(lr){7-8} \cmidrule(lr){9-10} \cmidrule(lr){11-12}
Composition & Family & Rank & Cell & Space group & Support & $\Delta E$ & $\mu$ & $\Delta E$ & $\mu$ & $\Delta E$ & $\mu$ \\
\midrule
Ce$_2$FeCo$_{16}${}$^{\ast}$ & 2:17 & 212 & 57 & $R3m$ & 148 & $-0.008$ & 1.26 & $-0.011$ & 1.27 & $-0.011$ & 1.27 \\
Ce$_2$Fe$_2$Co$_{15}${}$^{\ast}$ & 2:17 & 182 & 57 & $R\bar{3}m$ & 199 & $-0.003$ & 1.35 & $-0.008$ & 1.32 & $-0.008$ & 1.31 \\
Ce$_2$Fe$_3$Co$_{14}${}$^{\ast}$ & 2:17 & 199 & 57 & $R\bar{3}m$ & 185 & $+0.020$ & 1.30 & $+0.012$ & 1.34 & $+0.012$ & 1.33 \\
CeCo$_{12}$ & 1:12 & 175 & 26 & $I4/mmm$ & 200 & $+0.012$ & 1.40 & $+0.012$ & 1.36 & $+0.014$ & 1.37 \\
CeCo$_{13}$ & 1:13 & 143 & 112 & $Fm\bar{3}c$ & 200 & $+0.018$ & 1.46 & $+0.013$ & 1.37 & $+0.013$ & 1.36 \\
Ce$_3$Fe$_8$Co & 1:3 & 235 & 36 & $R\bar{3}m$ & 200 & $+0.019$ & 1.31 & $+0.018$ & 1.22 & $+0.018$ & 1.22 \\
Ce$_2$Fe$_7$ & 2:7 & 156 & 36 & $P6_3/mmc$ & 200 & $+0.022$ & 1.48 & $+0.019$ & 1.44 & $+0.019$ & 1.42 \\
Ce$_2$Co$_{15}$Cu$_2$ & 2:17 & 345 & 38 & $P6_3/mmc$ & 184 & $+0.016$ & 1.03 & $+0.021$ & 1.05 & $+0.027$ & 1.07 \\
Ce$_2$Fe$_5$Co$_{12}${}$^{\ast}$ & 2:17 & 148 & 38 & $P6_3/mmc$ & 194 & $+0.039$ & 1.50 & $+0.024$ & 1.46 & $+0.024$ & 1.46 \\
CeFe$_2$Co$_{10}$ & 1:12 & 82 & 26 & $Immm$ & 127 & $+0.032$ & 1.57 & $+0.027$ & 1.50 & $+0.028$ & 1.51 \\
Ce$_3$Fe$_7$Co$_2$ & 1:3 & 258 & 36 & $R\bar{3}m$ & 200 & $+0.044$ & 1.22 & $+0.035$ & 1.13 & $+0.035$ & 1.13 \\
Ce$_2$Fe$_{14}$Co$_3${}$^{\ast}$ & 2:17 & 109 & 57 & $R\bar{3}m$ & 176 & $+0.051$ & 1.56 & $+0.035$ & 1.89 & $+0.035$ & 1.88 \\
CeFe$_{10}$Co$_2$ & 1:12 & 13 & 26 & $Immm$ & 188 & $+0.067$ & 2.03 & $+0.038$ & 1.93 & $+0.034$ & 1.88 \\
\bottomrule
\end{tabular}
\end{table}

\paragraph{A high moment alone does not make a candidate.}
Tables~\ref{tab:shortlist} and~\ref{tab:dftcand} overlap in one
composition, CeFe$_{10}$Co$_2$, rank 6 in Table~\ref{tab:shortlist}
and rank 13 by its largest group. DFT places all 20 compositions of
Table~\ref{tab:shortlist} at or above the yardstick and all but
CeFe$_6$Co$_6$, at 0.101~eV/atom, within the window. They carry
1.79~$\mu_{\mathrm{B}}$ per atom at the median, against 1.31 for the
whole shortlist. Yet by DFT they lie 0.063~eV/atom above the hull at the median, as the shortlist does at 0.065, and half of them rest on groups of at most three members, as in the shortlist. Of the six that
are top-tier, read by their largest groups, only CeFe$_{10}$Co$_2$ lies
within two bars, and the other five sit 0.042 to 0.069~eV/atom above
the hull. The screen thus sorts by moment and does not favor a low energy or a large support. For discovery, a predicted moment is a test
that a candidate must pass, not the order in which to pursue
candidates. Candidates are read by support and energy, as Table~\ref{tab:dftcand} is, and the screen tests whether each is magnetic. CeFe$_{10}$Co$_2$ is the one composition at the top of both
readings, with the largest moment of Table~\ref{tab:dftcand}.

\paragraph{The full optimization changes no reading.}
Every DFT value so far was computed with the cell fixed at the potential's and the positions relaxed (Methods). A full optimization of cell and positions then followed for 16 structures: the 13 of Table~\ref{tab:dftcand}, two BaCd$_{11}$-type candidates, and the yardstick CeFe$_2$. The two, CeFe$_9$Co$_2$ and CeFe$_2$Co$_9$, lie outside the table, with supports of 98 and 92 just short of the top tier. All 16 keep their types. The last two columns of Table~\ref{tab:dftcand} give the result for the 13. Their cells change by $-2.7$\% to $+3.6$\% in volume, their formation energies by at most 0.006~eV/atom in either direction, and their moments by at most 0.06~$\mu_{\mathrm{B}}$ per atom. The three readings of the table therefore stand: Ce$_2$FeCo$_{16}$ and Ce$_2$Fe$_2$Co$_{15}$ stay below the MP hull, all 13 stay within two bars of it, and all 13 stay above the yardstick. The two BaCd$_{11}$-type candidates change by as little, and both stay outside the table. CeFe$_9$Co$_2$ still lies above two bars, at 0.063~eV/atom against 0.062 before. CeFe$_2$Co$_9$ lies within two bars, at 0.023 against 0.019 before, and only its support keeps it out. The yardstick contracts by 3.4\% in volume, and its moment falls from 0.89 to 0.76~$\mu_{\mathrm{B}}$ per atom. Every candidate stays above either value.

\section{Discussion}

This paper asked which compositions of cerium with cobalt, iron, and copper carry a net moment, and in which structures. The route answers with candidates, not with a prediction that any of them forms. In 159 unlisted compositions, those absent from the training corpora, DFT places 313 structures within 0.10~eV/atom of the hull, with a moment at or above that of CeFe$_2$. Among those of the 159 that CIF-LLaMA returned consistently, thirteen lie within two bars of the hull, 0.04~eV/atom (Table~\ref{tab:dftcand}). Five of the thirteen lie inside a solid solution that experiment has made~\cite{fartushna2018phase}, and eight have no known phase. Three findings about the route reach beyond this chemistry.

First, generative language models need no property or structure type as input to search a chemistry. The fine-tuning set alone steered the composition model: it recovered none of the seven held-out phases before fine-tuning and all seven after (Results, ``The composition model and its candidate compositions''). From a cell composition alone, CIF-LLaMA wrote the known structure in four of five valid CIFs for compositions absent from its training split (Results, ``CIF-LLaMA fine-tuning and the format check''). It also returned a structure type outside the eight families of the search, the BaCd$_{11}$ type. The five compositions inside the solid solution validate the two generative models against experiment, since neither model had seen them (Results, ``DFT results''). The models knew the series from a few of its members, so the five show unseen compositions written in the known types of their family. Any generative search can apply these two tests: known phases held out of training, and compositions that experiment has made but the models have not seen.

Second, the generator's repetition is evidence. A composition is read by its largest group of identical relaxed structures, the structure the generator agrees on, not by its single lowest energy, which one stray structure can set. The match to the family type and the share that DFT keeps within 0.10~eV/atom of the hull both rise with the size of that group, its support (Results, ``Distinct structures'' and ``DFT results''). The seven held-out phases calibrate the reading: all returned in their known types at full or nearly full support (Results, ``Calibration against known phases and DFT''). The support is therefore a measure of reliability, not of stability. It needs no DFT, and any generator sampled many times offers it. Its price is the 723 singletons, which the reading passes over.

Third, a universal potential and a learned screen make a generative search of this size feasible. Together they reduced 167,823 valid structures to a shortlist of 371 for DFT, which reproduces the potential's energies to 0.011~eV/atom on average. The larger uncertainty is the hull, not the potential. By DFT, nine in ten shortlisted structures reach the moment of CeFe$_2$, and all of the first hundred do (Results, ``DFT results''). The screen is a test that a candidate must pass, not the order in which to pursue candidates. The seven held-out phases passed through every stage, so each tool was calibrated in the same run as the candidates.

For the system itself, the candidates say three things. The candidates are substitution series inside known structure types, not new types. All thirteen are members of the 2:17, 1:12, 1:3, 2:7, and 1:13 families. As iron replaces cobalt in the 2:17 and 1:12 series of Table~\ref{tab:dftcand}, a larger moment comes with a higher energy above the hull. Copper, added for coercivity (Introduction), lowers the DFT moment wherever it replaces cobalt in the 1:12 compositions of Table~\ref{tab:shortlist}.

These results have limits. The work is computational throughout. Every DFT energy is taken on the MP hull at 0~K. A known phase absent from the MP could lower that hull, and the energies say nothing about entropy or kinetics. Within two bars, the energy above the hull says little about whether a phase forms. The known Ce$_2$Fe$_{17}$ lies 0.04~eV/atom above the hull (Table~\ref{tab:heldout}), and CeCo$_{12}$ lies within one bar of it, although with cobalt the 1:12 family forms only with a stabilizing third element (Table~\ref{tab:families}). Cerium's 4f states are described at the PBE level with no correction for their localization. The magnetization is the net moment of a collinear calculation from one ferromagnetic start, checked against PBE calculations and not against measurements. It is a necessary condition for ferro- or ferrimagnetic order, not proof of that order: Ce$_2$Fe$_{17}$ carries 2.0~$\mu_{\mathrm{B}}$ per atom by DFT here, yet orders with no net moment in experiment~\cite{jaballah2025structural}. It also says nothing about the other properties that a permanent magnet needs: a strong uniaxial anisotropy, an ordering temperature well above room temperature, and a microstructure that gives coercivity~\cite{coey2010magnetism,gutfleisch2011magnetic}.

The decisive next step is experimental. The eight compositions with no known phase lie 0.01 to 0.04~eV/atom above the hull, so they are proposed as metastable phases, and the five do not show that any of them forms. For the eight the next step is synthesis, X-ray diffraction against the structures of Table~\ref{tab:dftcand} and Fig.~\ref{fig:structures}, and measurement of magnetization and ordering temperature. CeFe$_{10}$Co$_2$ carries the largest moment of the eight. For the five the route adds an ordered structure with its DFT energy and moment. Their alloys exist, and the next step is to compare the values of Table~\ref{tab:dftcand} with measurements on them. Beyond Table~\ref{tab:dftcand}, the discovery cells, where no family type is expected, returned candidates too. Three 1:11 compositions in the BaCd$_{11}$ type, CeFeCo$_{10}$, CeCo$_{10}$Cu, and CeFe$_2$Co$_9$, lie within two bars of the hull with moments above that of CeFe$_2$ (Results, ``DFT results''). They have less support than the thirteen and are further candidates for synthesis. The next calculations test competing magnetic orders and give the anisotropy.

The route itself can be applied to another chemistry. The composition model is retrained in minutes with that chemistry's known phases held out (Methods), and CIF-LLaMA, the potential, and the screen need no retraining. Such a search still answers with candidates, but each comes with evidence: its support, an energy with its bar, and a moment that DFT has tested.

\section{Methods}

\subsection{Candidate compositions from a composition language model}

CIF-LLaMA, the structure generator described below, needs
a list of compositions to prompt with. We obtained that list from a small causal language model over element sequences, following the material transformers approach of Fu et al.~\cite{fu2023material}, whose representation is adopted here. The
training corpora, built here from seven datasets with a magnetic gate,
and the sampling restricted to the target system are this work's own.
A composition is written as a sentence of
element symbols. Each symbol is repeated as many times as the element
occurs in the integer formula, and the symbols are ordered by increasing
Pauling electronegativity, so that SrTiO$_3$ becomes ``Sr Ti O O O''. A
causal model trained on such sentences learns the grammar of inorganic
compositions, and it is steered toward a property by the choice of
training set rather than by conditioning tokens. Here the target
property is ferromagnetic or ferrimagnetic order, and the target system is cerium with cobalt, iron, and copper.

\subsubsection{Training corpora for the composition model}

\begin{figure}[tbp]
\centering
\includegraphics[width=\textwidth]{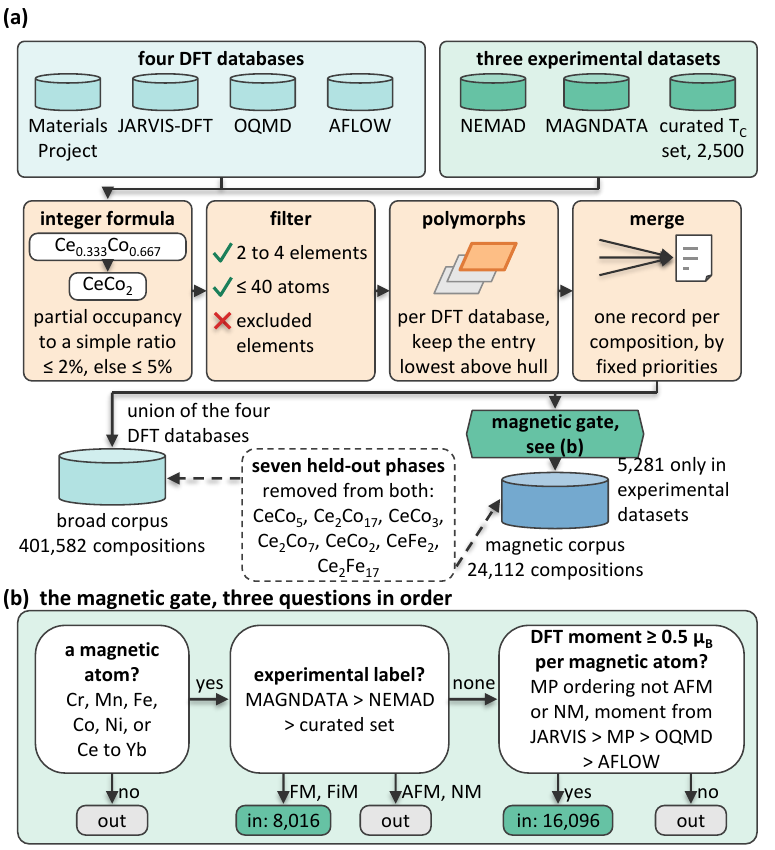}
\caption{Construction of the two training corpora. (a) Records from
four DFT databases and three experimental datasets are reduced to
integer formulas, filtered, and merged into one record per
composition. The broad corpus is the union of the four DFT databases, and the magnetic corpus is every merged record that passes the gate. (b) The
gate asks three questions in order. Is a magnetic atom present? Does
an experimental label say ferromagnetic (FM) or ferrimagnetic (FiM),
which admits, or antiferromagnetic (AFM) or nonmagnetic (NM), which
excludes? Without a label, is the DFT net moment at least
$0.5$~$\mu_{\mathrm{B}}$ per magnetic atom with no AFM or NM ordering
in the MP? The counts are the compositions admitted at each exit.}
\label{fig:corpora}
\end{figure}

Two composition corpora were built from seven datasets. Four are DFT
databases: the MP~\cite{jain2013commentary},
JARVIS-DFT~\cite{choudhary2020joint}, the OQMD~\cite{kirklin2015open},
and the ICSD catalog of AFLOW~\cite{curtarolo2012aflow}. Three are experimental: the NEMAD
magnetic-materials database~\cite{itani2025nemad},
MAGNDATA~\cite{gallego2016magndata}, and a curated set of 2,500
experimental Curie temperatures~\cite{abediorang2025curie}.
Fig.~\ref{fig:corpora}a summarizes the construction, and
Fig.~\ref{fig:corpora}b the magnetic gate.

Every record was reduced to an integer formula. Fractional site occupancies were rounded to the nearest simple fraction within 2\%, so that Ce$_{0.333}$Co$_{0.667}$ becomes CeCo$_2$. Where no simple fraction lies that close, or where the nearest one gives a formula of more than 40 atoms, a coarser fraction within 5\% was taken. Records with a single
element, with more than four elements, with more than 40 atoms in the
integer formula, or with a noble gas or an element from polonium onward, other than thorium and uranium, were dropped. The atom cap bounds the length of the token
sequence. It costs no chemistry of interest, since the structure families defined below (Table~\ref{tab:families}) all have small formula units, from 3 atoms for CeCo$_2$ to 20 for the Nd$_6$Fe$_{13}$X type~\cite{buschow1977intermetallic,allemand1990new}.
Polymorphs and duplicate entries were collapsed within each database
to the entry lowest above the hull, so that a composition is seen once
in training and the magnetic gate reads one moment per composition.

The broad corpus is the union of the four DFT databases and holds
401,582 compositions. It teaches the model the general grammar of
inorganic compositions.

The magnetic corpus is the subset of the merged records that passes a
gate of three questions, asked in order (Fig.~\ref{fig:corpora}b).
First, the composition must contain a magnetic atom, one of Cr, Mn,
Fe, Co, Ni, or a lanthanide from Ce to Yb. Second, an experimental
label, where one exists, decides: in for ferromagnetic or
ferrimagnetic, out for antiferromagnetic or nonmagnetic, whatever the
DFT databases say. Third, without a label, DFT decides: out if the MP reports an antiferromagnetic or nonmagnetic ordering, in if the DFT net moment is at least $0.5$~$\mu_{\mathrm{B}}$ per magnetic atom. Where several sources answer a question of the gate, an experimental magnetic label is taken from MAGNDATA, then NEMAD, then the curated set, and a DFT moment from JARVIS, then the MP, OQMD, and AFLOW.
Where NEMAD gives no ordering type, a record with only a Curie temperature counts as ferromagnetic and one with only a N\'eel temperature as antiferromagnetic. LaCo$_{13}$, with only a Curie temperature of 1,290~K in NEMAD, thus enters at the second question. The magnetic corpus holds 24,112 compositions, 8,016 admitted at the second question and 16,096 at the third.

Seven known Ce-Co and Ce-Fe phases were removed from both corpora
before training: CeCo$_5$, Ce$_2$Co$_{17}$, CeCo$_3$, Ce$_2$Co$_7$,
CeCo$_2$, CeFe$_2$, and Ce$_2$Fe$_{17}$. Their later reappearance among the composition model's samples then tests recovery rather than memorization.

\subsubsection{The composition model and its training}

The model is a decoder-only transformer in the Llama
style~\cite{touvron2023llama} with 8 layers, 8 attention heads, and a
width of 320, for 9.96~million parameters. Its vocabulary is the 118 element symbols and four special tokens. Fig.~\ref{fig:composition} summarizes this section and the two that follow.

Training has two phases (Fig.~\ref{fig:composition}a). The model is
first trained on the broad corpus and then fine-tuned on the
magnetic corpus, starting from the best checkpoint of the first
phase, with the AdamW optimizer~\cite{loshchilov2019adamw} and a
cosine learning
rate schedule in both phases. Each phase uses batches of 256 compositions. The optimizer has a weight decay of 0.1 and betas of 0.9 and 0.95. The learning rate rises over the first 3\% of a planned horizon of 20 epochs in the broad-corpus phase and 300 in fine-tuning. It peaks at $3\times10^{-4}$ and $5\times10^{-5}$, respectively, and the cosine schedule then lowers it to a tenth of the peak at the horizon. A phase stops under a patience rule,
once its loss on a validation split of 5\% of the corpus has not
fallen for 8 consecutive epochs in the broad-corpus phase or 12 in
fine-tuning, and the best checkpoint is kept. Both phases stopped early, and
together they took about 15 minutes on one NVIDIA A100 GPU. Their
validation-loss curves are shown in Supplementary
Fig.~S1 (Supplementary Note~S1).

\subsubsection{Composition generation and evaluation}

Compositions are sampled autoregressively at a temperature of 0.8. A
sample is kept only if it terminates with the end token, has two to
four elements, and has at most 40 atoms. Two sets of samples were
drawn in this way (Fig.~\ref{fig:composition}b). The evaluation
samples test the model. The restricted runs supply the candidate
compositions for structure generation.

The evaluation samples are unconditional
(Fig.~\ref{fig:composition}b, left). Each starts from the start token
alone, and any element may follow. The broad-corpus and the
fine-tuned model were each assessed on 100,000 kept samples by the
measures of Fu
et al. Uniqueness is the fraction of distinct reduced formulas among
the samples, and novelty the fraction of unique formulas absent from
a reference corpus, which is named with each value. Fu et al.'s validity screen, a charge-balance test written for ionic
chemistries~\cite{davies2019smact}, has no meaning for metallic
phases and was not applied. Recovery is instead the number of the
seven held-out phases that reappear. The outcomes are reported in Results under ``The composition model and its candidate compositions''.

The candidate compositions come from the second set of samples, the
restricted runs (Fig.~\ref{fig:composition}b, right), in which only
formulas of Ce, Co, Fe, and Cu can be written. The model cannot be told
which chemistry to write, so the restriction is built into the
sampling. Every sample starts with the token for Ce, the least
electronegative element of the system and therefore the first symbol
of every formula in it. At every later step only five tokens may be drawn: Ce, Co, Fe, Cu, and the end token. The sequence
``Ce Ce Co Co Co Co Co Co Co'', for example, is the formula
Ce$_2$Co$_7$. A sample is kept under the same three checks as before,
and sampling continued until 500,000 samples had passed them.

The 500,000 kept samples are then cleaned in four steps, named on the
arrows of Fig.~\ref{fig:composition}c. The step \emph{multiples reduced} counts a multiple as its reduced formula, so Ce$_4$Fe$_{34}$ counts as
Ce$_2$Fe$_{17}$. The step \emph{dilute dropped} removes a composition with 85\% or more of its atoms on one element unless it matches one of the structure families defined below. The exception keeps the transition-metal-rich families, which hold real compounds above that share (LaCo$_{13}$ is 93\% Co). The step \emph{known ones dropped} removes every composition present in either training corpus. The rest are called unlisted. The word says that a composition is absent from the corpora, not that it has never been made. The seven held-out phases were removed from both corpora, so they count as unlisted (see the next section). The step \emph{Ce-Cu set aside} takes out the Ce-Cu binaries, which cannot host 3d ferromagnetism. The unlisted compositions with Co, Fe, or both are the candidates, and their counts are reported in Results.

Each candidate then receives a family label rather than a rank (Fig.~\ref{fig:composition}c). A composition-only model says
nothing about structure. A composition whose stoichiometry matches a known rare-earth transition-metal structure family, however, names the structure type against which its structures are compared, and the cell sizes at which that type can be expected. The label never reaches the generator, which takes only a cell composition (see ``Cell compositions and sampling''), and every valid structure enters the energy stage described below whether it matches that type or not. The families carry, in addition, the accumulated
knowledge of which structure types make useful permanent
magnets~\cite{coey2010magnetism,gutfleisch2011magnetic}.

Table~\ref{tab:families} lists the eight families and the ratio of transition-metal to rare-earth atoms that assigns a composition to a family. Six families are structure types of the
binary rare-earth transition-metal compounds. With iron or cobalt, the 1:12 family forms only with a stabilizing third element, and the 6:13:1 family is the
ternary Nd$_6$Fe$_{13}$X type.

\subsubsection{Compositions selected for structure generation}
The candidates are unranked, so the selection follows rules rather than a score. Two groups were taken to structure generation
(Fig.~\ref{fig:composition}c), both drawn from the candidates of the previous section, the unlisted compositions with Co, Fe, or both. The first group, \emph{in a family}, holds every candidate that
matches one of the eight families of Table~\ref{tab:families}. The second group, \emph{off family}, holds every candidate that matches no family
and has a cerium content of at most 20 at.\%. The bound
confines the off-family search to the transition-metal-rich side of
the system, where the moment is carried by the transition-metal
sublattice. Copper is not required in either group, so the selected
compositions span binaries, ternaries, and quaternaries of Ce with Co, Fe,
and Cu. The two groups hold 1,436 and 1,336 compositions, 2,772 in all.

The seven held-out phases named above are among the
selected compositions (dashed box in Fig.~\ref{fig:composition}c), and they
are treated as controls throughout. Their structures are tabulated, so they test whether the generator returns a known structure type from the composition alone. They also calibrate the reading of a composition, the magnetism screen, and the DFT stage, all described below. Three of them have two polymorphs, and eight of their ten structures are training CIFs of CIF-LLaMA at the cells prompted, so for the structure stage they test reproduction. CeCo$_2$, a test-split CIF, and Ce$_2$Co$_7$ in the Gd$_2$Co$_7$ type, absent from the corpus, test recovery. The seven are known phases, and from ``Relaxation of the valid structures'' on, the counts of unlisted compositions in Results exclude them.

\subsection{Crystal-structure generation with CIF-LLaMA}

CIF-LLaMA is the 8-billion-parameter Llama 3 language
model~\cite{grattafiori2024llama} fine-tuned to write CIFs. Its prompt
is the number of atoms of each element in one unit cell, listed in
electronegativity order, which we call the cell composition. The prompt therefore fixes the cell size. Given the prompt, the model
writes the rest of the CIF token by token. The CIF gives the space group and the lattice, and then lists the asymmetric unit, the symmetry-distinct atomic sites, each with its Wyckoff multiplicity and fractional coordinates.

Two prior works set the pattern. CrystaLLM~\cite{antunes2024crystal}
trained a GPT-style model from scratch on CIFs in a normalized form,
and it supplies the corpus, the CIF format, and the validity checks
used here. Gruver et al.~\cite{gruver2024fine} showed that a
text-pretrained Llama 2 can be adapted with low-rank adapters to write
inorganic structures. CIF-LLaMA combines the two: Llama 3 adapted to the CrystaLLM corpus with low-rank adapters and an extended tokenizer, so that the crystallographic vocabulary is handled as whole tokens.

\subsubsection{CIF-LLaMA training data and tokenization}

The training corpus is the CrystaLLM dataset~\cite{antunes2024crystal}:
2,285,719 DFT-relaxed structures from the MP, the
OQMD~\cite{kirklin2015open}, and NOMAD~\cite{draxl2019nomad}, spanning
89 elements with one to ten
elements per compound. No two structures share both cell composition
and space group. Every structure
was written as a CIF by pymatgen~\cite{ong2013pymatgen} with a
symmetry-finding tolerance of $0.1$~\AA{}.

The CIFs follow the CrystaLLM format, whose conventions the generator
reproduces. The data-block header carries the cell composition in
place of the reduced formula. The list of symmetry operators is reduced to the identity, so the declared space-group symbol alone defines the operators,
and the CIF lists only the asymmetric unit, with the multiplicity of
every site. All numbers are rounded to four decimal places, which matters when generated CIFs are parsed back (see ``Reconstruction of generated CIFs''). The one addition to the CrystaLLM format is an end-of-file marker, \texttt{<|end\_of\_cif|>}, which closes every training CIF.

The tokenizer of the base model, Llama 3 (see the next section), was extended with 289 tokens. The CIF tags, the space-group symbols of the corpus except Cc, and the element symbols missing from the Llama 3 vocabulary are thus each one token. One of the 289 is the end-of-file marker.

The corpus was shuffled once with seed 42 and split 80/10/10 into
1,828,575 training, 228,571 validation, and 228,573 test CIFs. No CIF exceeds the 8,192-token context of Llama 3, so the model was trained on every training CIF.

\subsubsection{The base model and its fine-tuning}

The base model is Llama 3 8B, released as
Meta-Llama-3-8B~\cite{grattafiori2024llama}, with 8.03~billion parameters in 32 decoder layers. Fine-tuning used low-rank adaptation
(LoRA)~\cite{hu2022lora}. Every linear projection of the attention
and feed-forward blocks received a rank-16 adapter with scaling
factor $\alpha = 32$ and adapter dropout 0.05, and the base weights
stayed frozen. Two further sets of weights were trained without
adapters, because the new tokens have no pretrained representation:
the input embedding rows of the 289 new tokens and the whole output
projection. Adapters, embedding rows, and output projection together
amount to about 570~million trainable parameters.

The run used one node of the NCSA Delta system with eight NVIDIA H200
GPUs. The objective was causal language modeling on the training
CIFs for two epochs, with an effective batch size of 32 CIFs per
optimizer step and the AdamW optimizer without weight decay. The
learning rate warmed up over the first 3\% of the steps to its peak
of $10^{-4}$ and then decayed on a cosine schedule to zero. The
run took 23.5 hours in bfloat16 precision, and its loss trajectory is reported in Results under ``CIF-LLaMA fine-tuning and the format check''.

After training, the LoRA weights were merged into the base model, and
the trained embedding rows and output projection replaced the
originals. This merged model with the extended tokenizer is
CIF-LLaMA, the generator used for every structure of this work.

\subsubsection{Cell compositions and sampling}

A prompt is the first line of a CIF, the data-block header that holds
the cell composition, written exactly as in the training CIFs. Ce$_2$Co$_{17}$ at three
formula units per cell is thus prompted as \texttt{data\_Ce6Co51}. A
structure whose cell size is never prompted can never be found, so
the choice of cells decides what the search can see.

One rule sets the cells for every selected composition: every
integer multiple of the reduced formula with 4 to 112 atoms is
prompted, and 200 CIFs are generated at each. Ce$_2$FeCo$_{15}$Cu,
a 19-atom formula, is thus prompted at 19, 38, 57, 76, and 95 atoms.
The cell-size range is set by the families of Table~\ref{tab:families}. Its
upper bound is the
112-atom conventional cell of the NaZn$_{13}$ type, the largest of the
eight, and its lower bound lies below the 6-atom cell of the CaCu$_5$
type, the smallest. The same range applies to every composition, so no cell choice depends on the family label. The 2,772
compositions give 11,709 prompt cells, between 2 and 36 per
composition, and 2,341,800 generated CIFs.

Sampling used a temperature of 0.8, nucleus truncation at 0.90~\cite{holtzman2020curious}, top-$k$ truncation at 50, a repetition penalty of 1.05, and at most 4,096 new tokens per CIF. A CIF terminates only at the end-of-file marker or at that limit. The
generation ran on NVIDIA A100 GPUs for about 900 GPU-hours in all. Each
generated CIF carries its prompted cell composition in its
data-block header. The validity check described below compares that header with the CIF's two formula tags as reduced formulas. It also checks that the site multiplicities sum to the cell formula of the tag \texttt{\_chemical\_formula\_sum}. All 167,823 valid structures have their prompted cell composition, atom for atom.

Two kinds of cell are told apart after generation, and only there,
because a known structure type can be expected only in a cell that
holds it. A recovery cell is a conventional cell of the family's structure type (Table~\ref{tab:families}), or an integer multiple of it inside the cell-size range, and there the generator's return of the family's type can be checked. Every other cell is a discovery cell, where the search is for new structures. Of the 1,436 family compositions, 492 have a recovery cell among their prompted cells, the seven held-out phases among them. The others have none. Ce$_2$Co$_{17}$Cu, for example, has a 20-atom formula unit, and none of its cells of 20, 40, 60, 80, and 100 atoms is a multiple of 38 or 57. For those compositions, and for every off-family composition, every cell is a discovery cell.

Primitive sub-cells of a conventional cell, such as the 13-atom cell
of the ThMn$_{12}$ type and the 19-atom cell of the Th$_2$Zn$_{17}$
type, are prompted like any other multiple but count for discovery
only. The training CIFs describe a centered lattice in its conventional setting, and the generator rarely writes a primitive setting.

\subsubsection{Reconstruction of generated CIFs}

A CIF written by CIF-LLaMA lists the asymmetric unit, as its training data do (see above). Every coordinate is a separate number with four decimal places, and the operators of the declared space group expand each site to the full cell. A site on a
special position must then map onto itself.

\begin{figure}[!tp]
\centering
\includegraphics[width=0.92\textwidth]{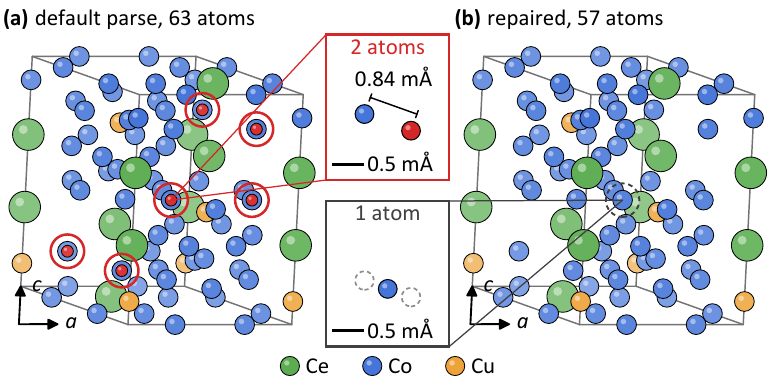}\\[2pt]
\includegraphics[width=0.92\textwidth]{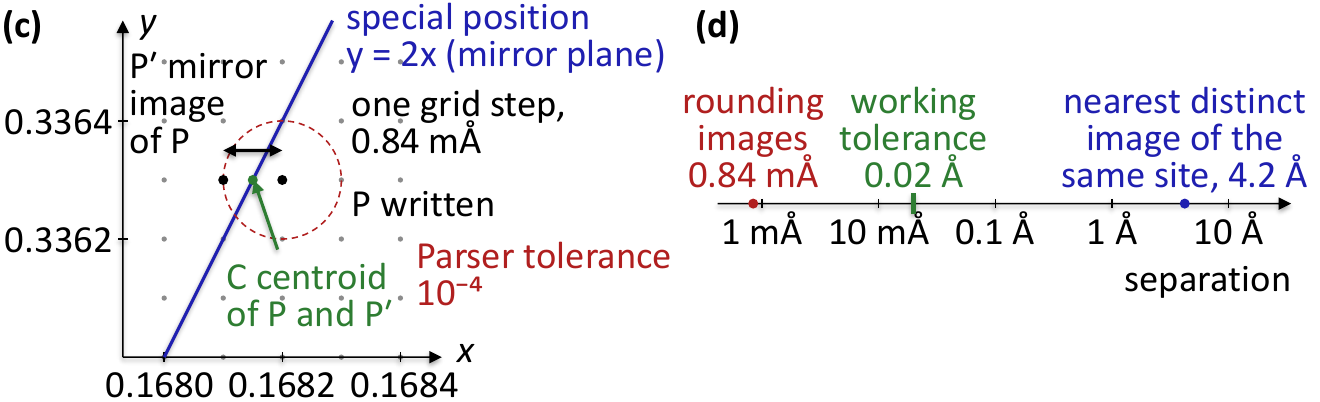}\\[2pt]
\includegraphics[width=0.92\textwidth]{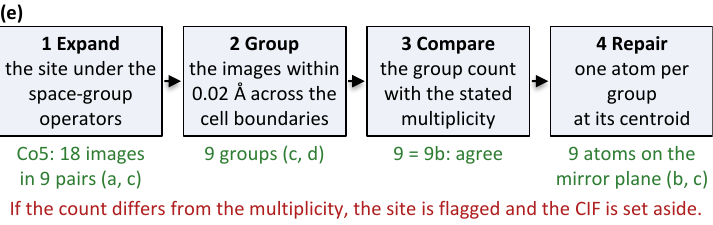}
\caption{Rounded coordinates on a special position in a generated
57-atom Ce$_2$Co$_{16}$Cu cell ($R3m$, $a = 8.44$~\AA), and their
repair. (a) Expanded at the default pymatgen tolerance, the cell holds
63 atoms. Each of the six surplus atoms (small red spheres, circled)
sits $0.84$~m\AA{} from the Co atom it should coincide with. (b) The
57-atom cell that the multiplicity-checked reader rebuilds from the
same CIF. The insets show one pair before and after the repair.
Both cells are viewed $15^{\circ}$ above the $ab$ plane with $c$
vertical, and atoms on the cell boundary are drawn at both ends.
(c) Site Co5 on the 9b position $(x, 2x, z)$ at the grid scale.
The written point $P$ lies half a grid step off the mirror line, its image $P'$ one step from $P$, and the reader replaces the pair by their
centroid $C$ on the line. The dashed circle is the parser tolerance.
(d) The three separations on a log scale: the rounding images, the
reader's tolerance, and the nearest distinct image of the same site.
(e) The four steps of the reader on site Co5, each with the panel
where its effect is seen.}
\label{fig:rounding}
\end{figure}

The written numbers break that condition. A special position is an
exact relation among the coordinates, such as $(x, 2x, z)$ on the
nine-fold site of $R3m$, or a value with no finite decimal form, such
as $1/3$. Written as independently rounded numbers, the coordinates
place the point off the position by up to half a unit in the last
decimal. An operator that should map the site onto itself then
produces a second atom one unit away, 0.84~m\AA{} ($8.4\times10^{-4}$~\AA{}) in a cell with $a = 8.44$~\AA{}. Whether a parser merges the pair depends on its
tolerance alone. The default of the pymatgen CIF parser, $10^{-4}$ in
fractional units, equals the separation, so expansion succeeds or
fails at random. One 57-atom CIF among 400 CIFs generated for Ce$_2$Co$_{16}$Cu, 200 each at its 38- and 57-atom cells, parses to
75, 63, or 57 atoms at half, one, or two times that tolerance
(Fig.~\ref{fig:rounding}). Left unrepaired, such a cell fails the bond-length criterion of the next section, which then
reports a chemical failure for an arithmetic one.

The multiplicity-checked reader therefore rebuilds each structure site
by site and tests the result against the multiplicity the CIF states
(Fig.~\ref{fig:rounding}e). It expands every listed site under the operators of the declared space group, groups the images
within $0.02$~\AA{} across the periodic boundaries, and compares the
number of groups with the stated multiplicity. Where they agree, each
group becomes one atom at its centroid, which satisfies the defining
relation of the special position exactly. Where they disagree, the
site is flagged and the CIF is set aside. A CIF in which every site
agrees is called resolved, and its rebuilt coordinates, written with
five decimal places, are called repaired. Of the 200 Ce$_2$Co$_{16}$Cu CIFs of the 57-atom cell, the pymatgen parser at its default tolerance gives the declared atom count for 81 as generated. After the repair the parser gives the declared atom count for 67 when the reader writes the coordinates at four decimals, and for all 200 at five.

The tolerance of $0.02$~\AA{} lies between the rounding step, about 0.8~m\AA{}, and the 2 to 4~\AA{} between distinct atoms, so values across that range give nearly the same result. With the tolerance varied from $0.001$ to $0.40$~\AA{} on the 400 Ce$_2$Co$_{16}$Cu CIFs, the reader resolved 198 to 200 of the 57-atom CIFs and 161 to 177 of the 38-atom CIFs. The spread at 38 atoms comes from CIFs that write a site farther off its special position than one rounding step, so that the separation of its images falls inside the range of tolerances tried. The safeguard
is the multiplicity comparison, not the tolerance. Too tight a
tolerance leaves images unmerged, too loose a tolerance merges
distinct atoms, and either way the group count differs from the
multiplicity and the CIF is flagged. The flag thus tests the coordinates against the stated multiplicities, two independent statements of the model, a test that none of the validity criteria of the next section makes. The outcomes for the selected compositions are reported in Results.

\subsubsection{Validity and structure-type comparison}

Two checks apply to the generated structures. The validity check asks whether a resolved CIF is well formed and self-consistent. The structure-type comparison asks whether a structure of a family composition has the structure type of its family, and it is made after relaxation, on the representatives (see ``Reading a composition from its relaxed structures'').

The validity check is the four-criterion procedure of Antunes et
al.~\cite{antunes2024crystal}, applied to the repaired CIF with the
operators of its space group inserted. The criteria are formula
consistency, multiplicity consistency, bond-length reasonableness,
and space-group consistency. In turn, the formula of the data-block header and those of the CIF's two formula tags must agree, and the site multiplicities must sum to the cell composition. Every bond must lie within 32\% of its expected
length, and symmetry analysis at $0.1$~\AA{} must return the declared
space group. A structure is valid only if it passes all four, and a CIF that fails is counted at the first criterion it fails, in the order listed. A CIF
flagged at reconstruction, or one that the procedure cannot parse,
counts as invalid, and validity rates are quoted against all generated CIFs.

The structure-type comparison serves two purposes. On the held-out phases it checks the generator against known structures, since the validity criteria say only that a CIF is well formed. On the unlisted compositions it says which candidates sit in a structure type of Table~\ref{tab:families}, whose magnetic role belongs to the
structure and not to the composition. A representative is matched against the template of its family's type with the pymatgen StructureMatcher~\cite{ong2013pymatgen} at its default tolerances, on primitive cells scaled to one volume. A match therefore names the structure type and says nothing about the cell. Matches are reported with the matcher's normalized root-mean-square displacement.

A template is the MP structure of the family's type. Where the family has a Ce member, its cobalt compound is the template, and for 2:17 and 2:7 both polymorphs serve. The three families without a Ce member use a compound of the same type with Ce on its rare-earth site: ThMn$_{12}$ and SmFe$_{12}$ for 1:12, LaCo$_{13}$ for 1:13, and Nd$_6$Fe$_{13}$Sn for 6:13:1. A held-out phase is compared with its own MP structure of the same polymorph (Results, ``Calibration against known phases and DFT'').

The template holds cerium and one host metal, and the matcher compares species, so every transition metal of the generated structure, copper included, is first mapped to the host. The comparison then asks only whether the cerium and transition-metal sublattices are arranged as in the type, and an ordered substituent that lowers the symmetry does not prevent a match. A reduced formula that differs from the template's after the mapping is a non-match.

\subsubsection{Format check on test-split CIFs}

Whether CIF-LLaMA writes well-formed and self-consistent CIFs was
checked on test-split CIFs, the first 35,000 CIFs of the shuffled test split (see ``CIF-LLaMA training data and tokenization''), about 15\% of it. Each prompt is
the header line of its CIF,
the cell composition alone, as in ``Cell compositions and sampling'', and one CIF was generated per prompt with the sampling settings of
that section, 12.5 GPU-hours in all.

Each output was parsed with the multiplicity-checked reader and assessed with the four validity criteria, both described above. Rates are quoted against all 35,000 generated CIFs. Each valid CIF was also compared with its own test CIF by the matcher of the previous section, element for element. That match rate is quoted against the valid CIFs whose reduced composition has no CIF in the training split, where a match cannot come from a memorized CIF of the composition. The outcomes are reported in Results under ``CIF-LLaMA fine-tuning and the format check'' and ``Structure generation for the selected compositions'', and by bin in Supplementary Table~S2.

\subsection{Relaxation and formation energy with a universal potential}

The structure stage described above produces 200 CIFs per prompted cell, far more than DFT can
relax, and all of them are unrelaxed
generator output. Every valid structure is therefore relaxed with a
universal machine-learned interatomic potential. The potential is
MACE-MPA-0~\cite{batatia2024foundation}, the medium model of the MACE
foundation series, trained on the relaxation trajectories of the
MP~\cite{deng2023chgnet} and the sAlex subset~\cite{barrosoluque2026open}
of the Alexandria database~\cite{schmidt2023machine}.

\subsubsection{Relaxation with MACE-MPA-0}

Every valid structure (see above) generated for the selected compositions is relaxed under one rule, from its repaired CIF, cell and positions
together, with the FIRE optimizer~\cite{bitzek2006structural} of the
Atomic Simulation Environment~\cite{larsen2017ase} and its Fr\'echet cell filter. A run stops when the largest force on the atoms and the cell, as the filter defines them, falls below 0.02~eV/\AA{} or after 300 steps. A run that has not converged after 300 steps keeps
its last energy and is flagged as unconverged. The relaxed structure
replaces the generated one from here on.

\subsubsection{Formation energy and the MP hull}

The potential gives the formation energy per atom of a relaxed
structure, $E_{\mathrm{f}}$, against its own relaxed elements, bcc Fe,
hcp Co, fcc Cu, and fcc Ce. The reference for every structure is the
convex hull of the MP phases of the Ce-Co-Fe-Cu system, the MP hull.
It is built with pymatgen~\cite{ong2008phase,ong2013pymatgen} from the formation energies of the 79 entries of the system as the MP summary served them in June 2026, database release 2026.04.13. They are 32 elemental, 40 binary, and 7 ternary entries (Supplementary Table~S4), and the hull's elemental references are fcc Ce, fcc Co, bcc Fe, and fcc Cu (mp-28, mp-102, mp-13, and mp-30). For a
structure of composition $\mathbf{x}$,
\begin{equation}\label{eq:dE}
\Delta E = E_{\mathrm{f}} - E_{\mathrm{f}}^{\mathrm{hull}}(\mathbf{x}),
\end{equation}
where $E_{\mathrm{f}}^{\mathrm{hull}}(\mathbf{x})$ is the lowest
formation energy per atom that a mixture of the MP phases reaches at
that composition. $\Delta E$ is positive above the MP hull and
negative below it. The potential's energies are thus taken on the MP's scale. The two scales differ in their cobalt reference, hcp for the potential and fcc for the MP, and ``Calibration against known phases and DFT'' in Results gives the offset between them.

Only relaxed structures within the window, a $\Delta E$ of at most 0.10~eV/atom, enter the reading of a composition. The window is the one that generative
studies use for metastability~\cite{gruver2024fine,zeni2025generative},
and it is wider than the 90th percentile of the energy above the hull
of known metastable inorganic phases, 0.067~eV/atom~\cite{sun2016thermodynamic}.

\subsubsection{Reading a composition from its relaxed structures}

The relaxed structures within the window, the near-hull structures,
are grouped by composition into distinct structures. Two fall into
one group when the StructureMatcher of ``Validity and structure-type comparison'', at the same tolerances, finds them identical. A structure that matches no other is a group of one, a singleton.

Every group is represented by its medoid, the member with the
smallest mean displacement to the other members. The representative is the structure that the structure-type comparison above matches, that the magnetism screen of the next section ranks, and that DFT computes (see ``The DFT set'').

A composition is read from its largest group by two numbers. The
\emph{support} is the number of members of that group, and the
\emph{value} is its median $\Delta E$. Support says how consistently
the generator returned the structure, and a group that holds all 200
CIFs of a cell has full support there. Groups are formed across the
cells of a composition, so a support can exceed 200. Value says where the
potential places the structure. Compositions are ranked by support
and, at equal support, by value. Both are reported with the cell that
holds most members of the group and the space group of its
representative. A support of at least 100 makes a
composition top tier. The single lowest $\Delta E$ of a composition,
which one stray structure can set, plays no part in the reading.

The seven held-out phases, relaxed under the same rule, calibrate the
reading. A reproduced known phase should reach full support at its
conventional cell with its known structure type.

\subsection{Magnetism screen with SD-ChemGNN and MagSieve}

The energy stage described above asks whether a relaxed structure may form, and the magnetism screen asks whether it carries a large net magnetic moment. The screen ranks the representatives of the previous section, one for each distinct near-hull structure, by their net moment and cuts a shortlist at a known phase. The shortlist is the first part of the DFT set of the next section.

The screen uses two tools of a companion paper~\cite{wei2026sdchemgnn}, with the weights deployed there, unchanged. SD-ChemGNN, a graph network of chemical environment adaptive learning layers~\cite{chen2025chemgnn,tukur2025machine} trained on the MP, predicts from a structure its net magnetization per formula unit, the net moment that a ferromagnetic and a ferrimagnetic arrangement both carry. The prediction for a bare structure, the undecorated prediction, is the reported moment of every structure. The prediction for a collinear spin configuration written on the sites, the decorated mode, is the basis of MagSieve's ranking. The companion paper gives the architecture, the training corpus, and the test errors, a mean absolute error of $0.059~\mu_{\mathrm{B}}$ per atom for the undecorated model.

The screen runs in three steps. The first step scores every representative by its undecorated moment from its relaxed geometry, per atom, since, per formula unit, structures would sort by the size of their formula as much as by their magnetism. In the MP, Ce$_2$Co$_{17}$ carries $23.0~\mu_{\mathrm{B}}$ and CeCo$_5$ $6.54~\mu_{\mathrm{B}}$ per formula unit, but $1.21$ and $1.09~\mu_{\mathrm{B}}$ per atom. Every near-hull structure is scored in the same way, which tests whether the representative stands for its group (Results, ``Magnetism screen and shortlist'').

The second step ranks. For each representative MagSieve writes up to eight collinear spin configurations, scores them in the decorated mode, and selects one by the companion paper's classifier of magnetic ordering. For a structure classed as ferrimagnetic, a setting of this work selects the configuration with the cerium moments antiparallel to all transition-metal moments. The MagSieve score is the smaller of the undecorated prediction and the selected configuration's, per atom, so a configuration can only lower a score. The undecorated moment is reported, and the MagSieve score sets the rank.

The third step cuts the shortlist at the yardstick, the representative of the largest group of the held-out CeFe$_2$ ranked by the same score, and keeps every representative ranked at or above it. CeFe$_2$ is the established ferromagnet of the held-out set with the smallest moment, about 1~$\mu_{\mathrm{B}}$ per atom, so a known phase sets the lower edge of the list and no threshold is chosen by hand. The ranking and the shortlist were fixed before any DFT result of the set was known.

DFT then tests the screen on the whole shortlist. The measure is precision, the share of the shortlisted structures whose DFT moment per atom reaches that of CeFe$_2$ computed in the same run, counted per structure and per composition. A composition counts by the representative of its largest group, or of its best-ranked group where the largest is not computed. No recall is measured, since DFT computes no structure of an unlisted composition that ranks below the yardstick. A shortlisted structure of an unlisted composition that DFT places within the window and at or above the yardstick is called confirmed.

\subsection{The DFT set}

The energy stage and the magnetism screen together define the
structures that DFT computes.

\subsubsection{The set}

The first part of the DFT set is the shortlist in rank order,
numbered $N = 1$ upward, so that $N$ is the MagSieve rank. The second part is the three held-out phases that rank below the yardstick, one structure each, numbered after the shortlist. Four held-out phases are in the shortlist already in their known
types: Ce$_2$Fe$_{17}$ and Ce$_2$Co$_{17}$ with both polymorphs,
CeCo$_5$, and CeFe$_2$ as the yardstick itself. The seven phases thus
enter the set as nine control structures. The structures are the relaxed representatives of
their groups, each in the cell the potential relaxed it to. The set has 374 structures of 182 compositions. Their cells
hold 6 to 112 atoms, 36 at the median, and 13,876 atoms in all.

\subsubsection{DFT protocol}

Every structure of the set is computed by spin-polarized DFT with the PBE exchange-correlation
functional~\cite{perdew1996generalized}, projector-augmented-wave
potentials~\cite{blochl1994projector}, and a k-point mesh density of 1,000 per reciprocal
atom using the VASP simulation package~\cite{kresse1996efficiency}. Since this protocol follows the MP's PBE settings, the calculated DFT formation
energies can be placed on the MP hull. For four cobalt phases they lie 0.02 to 0.06~eV/atom below the MP's values (Results, ``DFT results''). The initial moments are 5~$\mu_{\mathrm{B}}$ for Co and Fe and 0.6~$\mu_{\mathrm{B}}$ for Ce and Cu, all parallel, so every run starts from a ferromagnetic arrangement. The MP's default values differ from these for two elements, 5~$\mu_{\mathrm{B}}$ for Ce and 0.6~$\mu_{\mathrm{B}}$ for Co. A run that starts cobalt at 0.6~$\mu_{\mathrm{B}}$ can settle in a low-moment solution, as two MP entries did (Results, ``DFT results''). The cell is kept fixed at the potential's cell, and only the atomic positions are relaxed. The formation energy per atom is referred to
elemental references computed with the same settings. Each run returns the relaxed positions, the formation energy, and the net magnetization (Supplementary Data~1). $\Delta E$ is taken on the MP hull of Eq.~\eqref{eq:dE}.

The cell is kept fixed because the potential's cells are close to the
MP's. On the 34 MP compounds of ``Calibration against known phases and DFT'' in Results, they differ
from the MP's cells by 1.9\% in volume at the median, which costs
0.003~eV/atom by the potential. A positions-only energy is thus expected to lie above the fully relaxed energy by a margin that is small against the window. A full optimization of cell and positions followed, under the protocol above, for the final candidates and the yardstick only (Results, ``DFT results''). The candidates are the 13 compositions listed there and the two BaCd$_{11}$-type candidates CeFe$_9$Co$_2$ and CeFe$_2$Co$_9$. Each started from its positions-only structure. The full optimization moved the energies of the final candidates by at most 0.006~eV/atom in either direction.

\section*{Data availability}
\noindent The result tables behind the numbers of this paper are available at \url{https://github.com/LaiWei36/CeMagGen}. Supplementary Data~1 gives the coordinates of the structures of the DFT set, as relaxed by the potential and as optimized by DFT, with their formation energies and DFT magnetizations. The generated structures, the other relaxed structures, and the other DFT outputs are available from the corresponding authors on request. The Materials Project data are available from the Materials Project~\cite{jain2013commentary} under the Creative Commons Attribution 4.0 License. Tables of the repository that hold entries of the CrystaLLM corpus~\cite{antunes2024crystal} keep its Creative Commons Attribution 4.0 License.

\section*{Code availability}
\noindent The programs of every stage of this work, from the composition model to the reading of the DFT results, are available at \url{https://github.com/LaiWei36/CeMagGen} under the MIT License. The repository also holds the trained composition model and the code that built its two corpora from the public databases, whose later releases may differ. The fine-tuned CIF-LLaMA is released with the repository as Llama-3-8B-CIF-LLaMA, an adapter to Meta-Llama-3-8B, under the Meta Llama 3 Community License. The repository's code merges the two into the model used here and checks the result. SD-ChemGNN and MagSieve are used as released with the companion paper at \url{https://github.com/LaiWei36/Sdchemgnn}, with the MagSieve setting given in Methods.

\section*{Acknowledgments}
\noindent This work used NCSA Delta-GPU at the National Center for Supercomputing Applications (NCSA) through allocation CIS261272 from the Advanced Cyberinfrastructure Coordination Ecosystem: Services \& Support (ACCESS) program, which is supported by U.S. National Science Foundation grants \#2138259, \#2138286, \#2138307, \#2137603, and \#2138296. Additional computational resources were provided by the Texas Advanced Computing Center at the University of Texas at Austin under the National Science Foundation Award \#2323116. Tej Lamichhane was supported by the U.S. National Science Foundation under the Engineering Research Initiation (ERI) Award CBET-2553457.

\section*{Author contributions}
\noindent Y.W.: Conceptualization, Methodology, Software, Writing -- original draft. H.C.: Software, Validation, Writing -- review \& editing. T.L.: Conceptualization, Writing -- review \& editing. L.W.: Validation, Writing -- review \& editing. H.Y.: Software. X.T.: Conceptualization, Methodology, Writing -- review \& editing.

\section*{Competing interests}
\noindent All authors declare no financial or non-financial competing interests.

\bibliography{npj_references}

\end{document}


\title[Supplementary Information]{Supplementary Information for: A generative language-model route from compositions to DFT-tested magnetic candidates in the Ce-Co-Fe-Cu system}

\author*[1]{\fnm{Yong} \sur{Wei}}\email{yong.wei@ung.edu}
\author*[2]{\fnm{Hanning} \sur{Chen}}\email{hanning.chen@austin.utexas.edu}
\author[3]{\fnm{Tej} \sur{Lamichhane}}\email{tlamichhane@uco.edu}
\author[1]{\fnm{Lai} \sur{Wei}}\email{lai.wei@ung.edu}
\author[4]{\fnm{Hongyu} \sur{Yan}}\email{hyyan060@gmail.com}
\author[1]{\fnm{Xiuping} \sur{Tao}}\email{xiuping.tao@ung.edu}

\affil[1]{\orgdiv{Department of Computer Science and Cybersecurity}, \orgname{University of North Georgia}, \orgaddress{\city{Dahlonega}, \state{GA} \postcode{30597}, \country{USA}}}

\affil[2]{\orgdiv{Texas Advanced Computing Center}, \orgname{University of Texas at Austin}, \orgaddress{\city{Austin}, \state{TX} \postcode{78758}, \country{USA}}}

\affil[3]{\orgdiv{Department of Engineering \& Physics}, \orgname{University of Central Oklahoma}, \orgaddress{\city{Edmond}, \state{OK} \postcode{73034}, \country{USA}}}

\affil[4]{\orgdiv{School of Engineering and Physical Sciences}, \orgname{Heriot-Watt University}, \orgaddress{\city{Edinburgh}, \state{Scotland} \postcode{EH14 4AS}, \country{UK}}}

\makeatletter
\renewcommand{\corrauthemail}{%
  \href{mailto:yong.wei@ung.edu}{\nolinkurl{yong.wei@ung.edu}}; %
  \href{mailto:hanning.chen@austin.utexas.edu}{\nolinkurl{hanning.chen@austin.utexas.edu}}%
}
\makeatother

\maketitle

\renewcommand{\thesection}{S\arabic{section}}
\renewcommand{\theHsection}{S\arabic{section}}
\setcounter{section}{0}
\renewcommand{\thetable}{S\arabic{table}}
\renewcommand{\theHtable}{S\arabic{table}}
\setcounter{table}{0}
\renewcommand{\thefigure}{S\arabic{figure}}
\renewcommand{\theHfigure}{S\arabic{figure}}
\setcounter{figure}{0}
\makeatletter
\def\@seccntformat#1{\@ifundefined{#1name}{}{\csname #1name\endcsname\ }\csname the#1\endcsname\hskip.5em}
\makeatother
\providecommand{\sectionname}{}
\renewcommand{\sectionname}{Supplementary Note}

\section{Training of the composition model}
\label{si:complmtrain}

\begin{figure}[htbp]
\centering
\includegraphics[width=\textwidth]{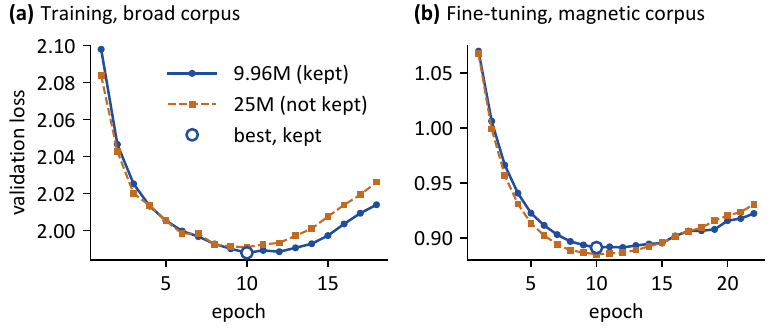}
\caption{Validation loss per training epoch of the composition model (9.96 million parameters, solid) and of a 25-million-parameter model trained the same way (dashed, not kept). (a) Training on the broad corpus. (b) Fine-tuning on the magnetic corpus. For the kept model, the open circle marks the epoch-10 checkpoint kept in each phase.}
\label{fig:si-complm-training}
\end{figure}

Fig.~\ref{fig:si-complm-training} compares the validation loss of the composition model (Methods) with that of a 25-million-parameter model trained the same way. Its lowest validation losses, 1.991 on the
broad corpus and 0.885 in fine-tuning, are close to those of the kept
model, 1.988 and 0.891. The larger model recovered six of the seven held-out phases, missing CeFe$_2$, against all seven for the kept model, and was not kept.

\section{Top-tier compositions after relaxation}
\label{si:toptier}

Table~\ref{tab:si-toptier} lists the 71 compositions whose largest group of identical relaxed structures has at least 100 members, the top tier (Methods, ``Reading a composition from its relaxed structures'', and Results, ``Distinct structures'').

\begingroup
\footnotesize
\begin{longtable}{llrlrrrr}
\caption{The 71 top-tier compositions after relaxation, ranked by
support and then by value. The seven held-out phases are marked with an asterisk. Family is that of Table~2 of the main text, or none for an off-family composition. Cell is the cell of the largest group in atoms, and space group that of its representative. Support is the number of members of the largest group, and value is its median $\Delta E$ on the MP hull from the potential, in eV/atom with the bar 0.02. $\mu$ is the representative's undecorated moment per atom from the magnetism screen in $\mu_{\mathrm{B}}$. Rank is the MagSieve rank, and ranks up to 371 form the shortlist.}
\label{tab:si-toptier}\\
\toprule
Composition & Family & Cell & Space group & Support & Value & $\mu$ & Rank \\
\midrule
\endfirsthead
\toprule
Composition & Family & Cell & Space group & Support & Value & $\mu$ & Rank \\
\midrule
\endhead
\bottomrule
\endlastfoot
CeFe$_3$Co$_2$ & 1:5 & 6 & $P6/mmm$ & 287 & $+0.095$ & 1.58 & 112 \\
CeFe$_3$Cu$_2$ & 1:5 & 6 & $P6/mmm$ & 274 & $+0.079$ & 1.03 & 358 \\
Ce$_2$FeCu$_3$ & 1:2 & 18 & $R\bar{3}m$ & 210 & $+0.053$ & 0.41 & 925 \\
Ce$_2$CoCu$_3$ & 1:2 & 18 & $R\bar{3}m$ & 208 & $+0.014$ & 0.15 & 1,204 \\
CeFe$_2$Co$_3$ & 1:5 & 6 & $P6/mmm$ & 203 & $+0.053$ & 1.38 & 192 \\
Ce$_2$Co$_3$Cu & 1:2 & 18 & $R\bar{3}m$ & 201 & $-0.012$ & 0.19 & 963 \\
CeCo$_2$$^{\ast}$ & 1:2 & 24 & $Fd\bar{3}m$ & 201 & $-0.009$ & 0.72 & 829 \\
Ce$_2$Co$_{17}$$^{\ast}$ & 2:17 & 38 & $P6_3/mmc$ & 200 & $-0.005$ & 1.18 & 260 \\
CeCo$_3$$^{\ast}$ & 1:3 & 36 & $R\bar{3}m$ & 200 & $-0.002$ & 0.83 & 490 \\
Ce$_2$Co$_7$$^{\ast}$ & 2:7 & 36 & $P6_3/mmc$ & 200 & $+0.000$ & 0.88 & 440 \\
Ce$_3$Co$_7$Cu$_2$ & 1:3 & 36 & $R\bar{3}m$ & 200 & $+0.002$ & 0.59 & 658 \\
CeFe$_2$$^{\ast}$ & 1:2 & 24 & $Fd\bar{3}m$ & 200 & $+0.010$ & 1.00 & 371 \\
CeCo$_5$$^{\ast}$ & 1:5 & 6 & $P6/mmm$ & 200 & $+0.011$ & 1.08 & 332 \\
CeCo$_{12}$ & 1:12 & 26 & $I4/mmm$ & 200 & $+0.012$ & 1.40 & 175 \\
Ce$_3$Co$_8$Cu & 1:3 & 36 & $R\bar{3}m$ & 200 & $+0.018$ & 0.64 & 604 \\
CeCo$_{13}$ & 1:13 & 112 & $Fm\bar{3}c$ & 200 & $+0.018$ & 1.46 & 143 \\
Ce$_3$Fe$_8$Co & 1:3 & 36 & $R\bar{3}m$ & 200 & $+0.019$ & 1.31 & 235 \\
Ce$_2$Fe$_3$Co & 1:2 & 12 & $P6_3/mmc$ & 200 & $+0.020$ & 0.93 & 433 \\
Ce$_2$Fe$_7$ & 2:7 & 36 & $P6_3/mmc$ & 200 & $+0.022$ & 1.48 & 156 \\
Ce$_3$CoCu$_5$ & 1:2 & 9 & $P\bar{6}2m$ & 200 & $+0.022$ & 0.21 & 948 \\
Ce$_3$Fe$_2$Co$_7$ & 1:3 & 36 & $R\bar{3}m$ & 200 & $+0.028$ & 0.88 & 424 \\
Ce$_3$FeCo$_8$ & 1:3 & 36 & $R\bar{3}m$ & 200 & $+0.029$ & 0.79 & 480 \\
CeFeCo$_4$ & 1:5 & 12 & $Cmmm$ & 200 & $+0.037$ & 1.18 & 259 \\
Ce$_3$Fe$_8$Cu & 1:3 & 36 & $R\bar{3}m$ & 200 & $+0.041$ & 1.30 & 252 \\
Ce$_3$Fe$_7$Co$_2$ & 1:3 & 36 & $R\bar{3}m$ & 200 & $+0.044$ & 1.22 & 258 \\
Ce$_2$Fe$_{17}$$^{\ast}$ & 2:17 & 38 & $P6_3/mmc$ & 200 & $+0.045$ & 1.55 & 92 \\
Ce$_3$FeCu$_5$ & 1:2 & 9 & $P\bar{6}2m$ & 200 & $+0.047$ & 0.40 & 752 \\
CeCo$_2$Cu$_3$ & 1:5 & 6 & $P6/mmm$ & 200 & $+0.048$ & 0.46 & 810 \\
Ce$_2$Co$_3$Cu$_{14}$ & 2:17 & 38 & $P6_3/mmc$ & 200 & $+0.051$ & 0.10 & 1,144 \\
Ce$_3$Fe$_2$Cu$_7$ & 1:3 & 36 & $R\bar{3}m$ & 200 & $+0.080$ & 0.45 & 832 \\
Ce$_3$Co$_2$Cu$_7$ & 1:3 & 36 & $R\bar{3}m$ & 200 & $+0.086$ & 0.11 & 1,265 \\
CeFe$_{13}$ & 1:13 & 112 & $Fm\bar{3}c$ & 200 & $+0.096$ & 1.93 & 24 \\
Ce$_2$Fe$_2$Co$_{15}$ & 2:17 & 57 & $R\bar{3}m$ & 199 & $-0.003$ & 1.35 & 182 \\
Ce$_2$Co$_{14}$Cu$_3$ & 2:17 & 38 & $P6_3/mmc$ & 199 & $+0.066$ & 0.99 & 375 \\
Ce$_2$Fe$_3$Cu$_{14}$ & 2:17 & 57 & $R\bar{3}m$ & 199 & $+0.079$ & 0.56 & 644 \\
Ce$_6$Fe$_{13}$Cu & 6:13:1 & 80 & $I4/mcm$ & 197 & $+0.054$ & 1.27 & 207 \\
Ce$_2$Fe$_{15}$Co$_2$ & 2:17 & 57 & $R\bar{3}m$ & 195 & $+0.071$ & 1.55 & 97 \\
Ce$_2$FeCo$_{15}$ & 2:17 & 36 & $P6_3/mmc$ & 195 & $+0.096$ & 1.36 & 180 \\
Ce$_2$Fe$_5$Co$_{12}$ & 2:17 & 38 & $P6_3/mmc$ & 194 & $+0.039$ & 1.50 & 148 \\
Ce$_2$FeCo$_3$ & 1:2 & 12 & $P6_3/mmc$ & 193 & $+0.029$ & 0.64 & 633 \\
Ce$_6$Fe$_{13}$Co & 6:13:1 & 80 & $I4/mcm$ & 190 & $+0.063$ & 1.11 & 297 \\
CeFe$_{10}$Co$_2$ & 1:12 & 26 & $Immm$ & 188 & $+0.067$ & 2.03 & 13 \\
Ce$_3$Co$_{13}$Cu$_2$ & 1:5 & 18 & $P6/mmm$ & 187 & $+0.028$ & 0.81 & 469 \\
CeFe$_{10}$Cu$_2$ & 1:12 & 26 & $Immm$ & 186 & $+0.079$ & 1.96 & 15 \\
Ce$_2$Fe$_3$Co$_{14}$ & 2:17 & 57 & $R\bar{3}m$ & 185 & $+0.020$ & 1.30 & 199 \\
Ce$_3$FeCu$_8$ & 1:3 & 36 & $R\bar{3}m$ & 184 & $+0.010$ & 0.31 & 1,080 \\
Ce$_2$Co$_{15}$Cu$_2$ & 2:17 & 38 & $P6_3/mmc$ & 184 & $+0.016$ & 1.03 & 345 \\
CeFeCo$_3$Cu & 1:5 & 12 & $P6/mmm$ & 184 & $+0.059$ & 1.03 & 366 \\
Ce$_2$Fe$_3$Cu & 1:2 & 18 & $R\bar{3}m$ & 182 & $+0.038$ & 0.73 & 541 \\
Ce$_2$Fe$_5$Cu$_{12}$ & 2:17 & 38 & $P6_3/mmc$ & 181 & $+0.083$ & 0.84 & 530 \\
Ce$_3$CoCu$_8$ & 1:3 & 36 & $R\bar{3}m$ & 180 & $-0.009$ & 0.20 & 1,263 \\
CeCo$_{10}$Cu$_2$ & 1:12 & 26 & $Immm$ & 180 & $+0.060$ & 1.08 & 308 \\
CeFe$_4$Co$_8$ & 1:12 & 26 & $I4/mmm$ & 177 & $+0.069$ & 1.58 & 79 \\
Ce$_2$Fe$_{14}$Co$_3$ & 2:17 & 57 & $R\bar{3}m$ & 176 & $+0.051$ & 1.56 & 109 \\
CeCo$_9$Cu$_2$ & none & 48 & $I4_1/amd$ & 171 & $+0.098$ & 1.17 & 263 \\
CeFe$_4$Cu & 1:5 & 6 & $P\bar{6}m2$ & 167 & $+0.070$ & 1.39 & 179 \\
Ce$_2$Fe$_{15}$Cu$_2$ & 2:17 & 38 & $P6_3/mmc$ & 164 & $+0.074$ & 1.54 & 101 \\
Ce$_2$Fe$_2$Co$_{12}$Cu$_3$ & 2:17 & 57 & $R\bar{3}m$ & 162 & $+0.068$ & 1.15 & 278 \\
CeFe$_4$Co & 1:5 & 6 & $P\bar{6}m2$ & 156 & $+0.043$ & 1.69 & 52 \\
Ce$_2$Co$_{12}$Cu$_5$ & 2:17 & 38 & $P6_3/mmc$ & 156 & $+0.058$ & 0.84 & 454 \\
Ce$_2$FeCo$_{16}$ & 2:17 & 57 & $R3m$ & 148 & $-0.008$ & 1.26 & 212 \\
CeFe$_4$Co$_2$ & none & 14 & $P4_2/mnm$ & 146 & $+0.068$ & 1.65 & 50 \\
CeFe$_2$Co$_2$Cu & 1:5 & 12 & $Cmmm$ & 133 & $+0.066$ & 1.13 & 295 \\
CeCoCu$_4$ & 1:5 & 12 & $Cmmm$ & 132 & $+0.040$ & 0.40 & 903 \\
CeFe$_2$Co$_{10}$ & 1:12 & 26 & $Immm$ & 127 & $+0.032$ & 1.57 & 82 \\
Ce$_2$Fe$_{16}$Cu & 2:17 & 57 & $R3m$ & 127 & $+0.063$ & 1.58 & 80 \\
CeCo$_8$Cu$_4$ & 1:12 & 26 & $I4/mmm$ & 116 & $+0.087$ & 0.84 & 452 \\
CeFeCo$_2$Cu$_2$ & 1:5 & 12 & $Cmmm$ & 110 & $+0.078$ & 0.81 & 512 \\
Ce$_2$CoCu$_{16}$ & 2:17 & 38 & $P\bar{3}m1$ & 102 & $+0.026$ & 0.06 & 1,215 \\
Ce$_3$Fe$_{12}$Co$_4$ & none & 38 & $P6_3/mmc$ & 102 & $+0.081$ & 1.52 & 124 \\
Ce$_3$Fe$_2$Cu$_4$ & 1:2 & 9 & $P\bar{6}2m$ & 100 & $+0.038$ & 0.39 & 845 \\
\end{longtable}
\endgroup

\section{Validity by prompted cell size}
\label{si:validity}

Tables~\ref{tab:formatcheck-size} and~\ref{tab:batch-size} give the
outcomes of the format check (Methods) and of the structure generation for the selected compositions (Results) by prompted cell size, the numbers
behind Fig.~4b of the main text.

\begin{table}[htbp]
\caption{Outcomes of the format check on the 35,000 test-split CIFs
by prompted cell size. Each prompt received one CIF. Resolved counts
the CIFs that pass reconstruction, valid those that also pass the four validity criteria, and bond failures those that fail at the bond-length
criterion. Rates are percentages of the CIFs of the bin.}
\label{tab:formatcheck-size}
\centering
\begin{tabular}{lrccc}
\toprule
Cell size (atoms) & CIFs & Resolved (\%) & Valid (\%) & Bond failures (\%) \\
\midrule
1 to 3 & 804 & 99.9 & 95.0 & 0.9 \\
4 to 20 & 30,136 & $>$99.9 & 96.6 & 2.9 \\
21 to 40 & 3,159 & 99.4 & 87.5 & 10.8 \\
41 to 60 & 427 & 99.1 & 56.4 & 40.0 \\
61 to 80 & 186 & 98.4 & 43.0 & 50.0 \\
81 to 100 & 134 & 96.3 & 54.5 & 34.3 \\
101 to 112 & 39 & 94.9 & 43.6 & 48.7 \\
Over 112 & 115 & 83.5 & 32.2 & 37.4 \\
\midrule
All & 35,000 & 99.8 & 94.5 & 4.5 \\
\bottomrule
\end{tabular}
\end{table}

\begin{table}[htbp]
\caption{Outcomes of structure generation for the selected compositions
by prompted cell size. Each cell received 200 CIFs. Resolved counts the CIFs that pass reconstruction, valid those that pass the four validity criteria, and bond failures those that fail at the bond-length criterion. Reaching the bond test counts those that pass reconstruction and the formula and multiplicity criteria and can be parsed. Rates are percentages of the CIFs of the bin.}
\label{tab:batch-size}
\centering
\begin{tabular}{lrcccc}
\toprule
Cell size & Prompt & Resolved & Valid & Bond & Reaching the \\
(atoms) & cells & (\%) & (\%) & failures (\%) & bond test (\%) \\
\midrule
4 to 20 & 874 & 86.3 & 31.2 & 50.8 & 82.3 \\
21 to 40 & 3,114 & 69.6 & 10.2 & 45.8 & 56.1 \\
41 to 60 & 1,797 & 81.7 & 7.0 & 61.5 & 68.6 \\
61 to 80 & 2,733 & 71.1 & 1.9 & 47.9 & 49.9 \\
81 to 100 & 2,001 & 71.1 & 2.1 & 41.8 & 43.9 \\
101 to 112 & 1,190 & 70.3 & 2.2 & 40.1 & 42.4 \\
\midrule
All & 11,709 & 73.4 & 7.2 & 47.8 & 55.0 \\
\bottomrule
\end{tabular}
\end{table}

\section{The entries of the MP hull}
\label{si:hull}

Table~\ref{tab:si-hull} lists the 79 MP entries from which the MP hull (Methods) is built.

\begin{table}[htbp]
\caption{The 79 MP entries of the Ce-Co-Fe-Cu system that define the MP hull (Methods), ordered by the number of elements and then by formula. $E_{\mathrm{f}}$ is the formation energy in eV/atom as the MP summary served it in June 2026.}
\label{tab:si-hull}
\centering
\footnotesize
\setlength{\tabcolsep}{3pt}
\begin{tabular}{llr@{\hspace{12pt}}llr@{\hspace{12pt}}llr}
\toprule
Entry & Formula & $E_{\mathrm{f}}$ & Entry & Formula & $E_{\mathrm{f}}$ & Entry & Formula & $E_{\mathrm{f}}$ \\
\midrule
mp-28 & Ce & 0.000 & mp-150 & Fe & $+0.148$ & mp-641526 & Fe$_{13}$Co$_3$ & $-0.027$ \\
mp-567332 & Ce & $+0.004$ & mp-1194030 & Fe & $+0.175$ & mp-18695 & Fe$_{15}$Co & $-0.009$ \\
mp-64 & Ce & $+0.035$ & mp-1245108 & Fe & $+0.279$ & mp-601820 & Fe$_3$Co & $-0.042$ \\
mp-20372 & Ce & $+0.075$ & mp-1096950 & Fe & $+0.477$ & mp-1225131 & Fe$_3$Cu & $+0.070$ \\
mp-20736 & Ce & $+0.109$ & mp-568345 & Fe & $+0.761$ & mp-1184311 & Fe$_3$Cu & $+0.132$ \\
mp-10024 & Ce & $+0.228$ & mp-1105572 & Ce$_2$Co$_{17}$ & $-0.062$ & mp-1184260 & Fe$_3$Cu & $+0.181$ \\
mp-102 & Co & 0.000 & mp-2216 & Ce$_2$Co$_{17}$ & $+0.092$ & mp-1084832 & Fe$_5$Co$_3$ & $-0.002$ \\
mp-1271142 & Co & $+0.010$ & mp-1188550 & Ce$_2$Co$_7$ & $-0.121$ & mp-1080603 & Fe$_7$Co & $-0.020$ \\
mp-1183710 & Co & $+0.011$ & mp-1196386 & Ce$_2$Co$_7$ & $-0.108$ & mp-601842 & Fe$_9$Co$_7$ & $-0.057$ \\
mp-54 & Co & $+0.025$ & mp-654 & Ce$_2$Fe$_{17}$ & $+0.016$ & mp-2090 & FeCo & $-0.055$ \\
mp-2647057 & Co & $+0.090$ & mp-1195962 & Ce$_2$Fe$_{17}$ & $+0.016$ & mp-1225016 & FeCo & $+0.048$ \\
mp-669382 & Co & $+0.118$ & mp-1183872 & Ce$_3$Cu & $+0.125$ & mp-1007852 & FeCo$_3$ & $+0.029$ \\
mp-1193227 & Co & $+0.119$ & mp-1006330 & Ce$_3$Cu & $+0.171$ & mp-1225083 & FeCo$_3$ & $+0.054$ \\
mp-1072089 & Co & $+0.199$ & mp-1213958 & Ce$_4$Fe & $+0.324$ & mp-1096987 & FeCo$_9$ & $+0.627$ \\
mp-30 & Cu & 0.000 & mp-542327 & Ce$_5$Co$_{19}$ & $-0.127$ & mp-1224945 & FeCu & $+0.172$ \\
mp-989695 & Cu & $+0.008$ & mp-1112 & CeCo$_2$ & $-0.234$ & mp-1224953 & FeCu$_3$ & $+0.106$ \\
mp-989782 & Cu & $+0.012$ & mp-570872 & CeCo$_3$ & $-0.148$ & mp-1184444 & FeCu$_3$ & $+0.181$ \\
mp-998890 & Cu & $+0.033$ & mp-764 & CeCo$_5$ & $-0.088$ & mp-1224977 & FeCu$_4$ & $+0.062$ \\
mp-1010136 & Cu & $+0.036$ & mp-636198 & CeCu & $+0.017$ & mp-1226892 & Ce$_2$(CoCu)$_5$ & $-0.068$ \\
mp-1059259 & Cu & $+0.156$ & mp-2801 & CeCu$_2$ & $-0.111$ & mp-1227675 & Ce$_2$Co$_{16}$Cu & $-0.044$ \\
mp-1120774 & Cu & $+0.180$ & mp-761 & CeCu$_5$ & $-0.104$ & mp-1188210 & Ce$_2$Fe$_{12}$Co$_5$ & $-0.016$ \\
mp-1056079 & Cu & $+1.983$ & mp-581942 & CeCu$_6$ & $-0.106$ & mp-1226659 & CeCo$_3$Cu$_2$ & $-0.072$ \\
mp-13 & Fe & 0.000 & mp-21708 & CeCu$_6$ & $-0.106$ & mp-1226692 & CeCo$_4$Cu & $-0.077$ \\
mp-1271068 & Fe & $+0.017$ & mp-204 & CeFe$_2$ & $-0.080$ & mp-1226668 & CeFeCo & $-0.152$ \\
mp-1271198 & Fe & $+0.055$ & mp-11317 & CeFe$_5$ & $-0.008$ & mp-1226680 & CeFeCu & $-0.031$ \\
mp-136 & Fe & $+0.098$ & mp-1183752 & Co$_3$Cu & $+0.119$ &  & &  \\
mp-1271128 & Fe & $+0.099$ & mp-601848 & Fe$_{11}$Co$_5$ & $-0.049$ &  & &  \\
\bottomrule
\end{tabular}
\end{table}

\clearpage
\section*{Supplementary Data 1}
\noindent\textbf{Atomic coordinates of the structures of the DFT set.} A plain-text file in three parts. Part A gives the 374 structures of the DFT set as optimized by DFT, with the atomic positions relaxed at the fixed cell. Part B gives the 16 structures of the full optimization of cell and positions. Part C gives the 374 structures as relaxed by the potential, which are the inputs of the runs of part A. Each structure is written in the POSCAR format of VASP, under a header with its number $N$ in the DFT set, its composition, its formation energy, and its $\Delta E$ on the MP hull. In parts A and B these are the DFT values, and the header also gives the net magnetization. In part C they are the potential's values.